\documentclass[12pt]{article}
\usepackage[utf8]{inputenc}
\usepackage[english]{babel}
\usepackage{graphicx}
\usepackage{amsmath}
\usepackage{amsfonts}
\usepackage{amssymb}
\usepackage{booktabs}
\usepackage{float}
\usepackage{multirow}
\usepackage[a4paper,margin=1in]{geometry}
\usepackage[hidelinks]{hyperref}
\title{A 6D hyperchaotic system with hidden attractors derived from Sprott's time-reversible system: dynamics, randomness and circuit implementation}
\author{\textbf{M. I. Kopp}$^{1}$}
\date{}
\begin{document}

\maketitle
\begin{center}
$^{1}$\textit{Institute for Single Crystals, NAS Ukraine, Nauky Ave. 60, Kharkiv 61072, Ukraine}
\end{center}

\bigskip

\begin{abstract}
In 2020 J.~C.~Sprott proposed the three-dimensional system $\dot x=y$, $\dot y=-x-\operatorname{sgn}(z)\,y$, $\dot z=y^2-\exp(-x^2)$, which is time-reversible, dissipative, has no equilibria and possesses a hidden strange attractor. In this work the signum function is replaced by the smooth function $\tanh(kz)$, which preserves time reversibility, and the system is extended to a six-dimensional (6D) hyperchaotic system with 13 terms and two cubic nonlinearities. The system has no equilibria for all parameter values, so all its attractors are hidden. With decreasing control parameter, a limit cycle gives birth to a torus in a Neimark--Sacker bifurcation, the torus locks into resonant cycles, and the disappearance of a resonant cycle in a saddle-node bifurcation leads to a hard transition to chaos with hysteresis; hyperchaos then develops through a smooth growth of the second Lyapunov exponent. For $a=2$ the Lyapunov exponents are $(0.123,\,0.023,\,0,\,-0.199,\,-0.931,\,-0.966)$ and the Kaplan--Yorke dimension is $3.73$. In the framework of the Leonov--Kuznetsov theory of hidden attractors, the limit cycle is approximated by the harmonic balance method, and the hyperchaotic attractor is localized by numerical continuation from the analytically found point. The perpetual points of the system are found: an invariant plane of unbounded solutions and two isolated points, whose neighbourhoods belong to the basin of the hyperchaotic attractor and reveal coexisting hidden periodic attractors that are missed by the bifurcation diagrams. The finite-time Lyapunov dimension computed on 4000 points of the attractor gives the upper estimate $3.84$ of its Hausdorff dimension. The bit stream generated by the system passes all fifteen NIST SP~800-22 tests, and an analog circuit with transistor-based hyperbolic tangent and Gaussian function generators reproduces the attractor in SPICE simulation.
\end{abstract}
\textbf{Keywords:} hyperchaos, hidden attractors, finite-time Lyapunov dimension, torus breakdown, multistability, circuit implementation

\section{Introduction}

In recent years, chaos theory has found applications in a wide range of engineering disciplines, including lasers \cite{1v}, power systems \cite{2v}, neural and genetic networks \cite{4v,5v}, cryptographic systems \cite{6v} and memristive systems \cite{7v}. Hyperchaotic systems, which have two or more positive Lyapunov exponents, exhibit more intricate behaviour than conventional chaotic systems: they stretch phase-space volumes in several directions simultaneously, which expands the possibilities for applications of chaos in higher-dimensional phase spaces \cite{10v}.

From a computational point of view, attractors are classified into self-excited attractors, whose basins of attraction intersect with arbitrarily small neighbourhoods of equilibria, and hidden attractors, whose basins do not \cite{LK2013,11v,Dud2016}. Hidden attractors cannot be found by starting a trajectory near an equilibrium point; systems without any equilibrium point form the simplest class of systems with hidden attractors. A hallmark of many such systems is multistability, i.e. the coexistence of several attractors for the same parameter values \cite{14v,15v,17v}. 
When several attractors coexist, their basins can have fractal boundaries, which limits the predictability of the final state \cite{DWS24}. The localization of hidden attractors requires special analytical-numerical procedures, such as the harmonic balance (describing function) method combined with numerical continuation \cite{LK2013,Chen2017} or the use of perpetual points \cite{Prasad2015,DudPLA2015}. The estimation of their dimension also requires care: the Kaplan--Yorke formula applied to the Lyapunov exponents of a single trajectory characterizes a typical trajectory, whereas a rigorous upper estimate of the Hausdorff dimension is provided by the finite-time Lyapunov dimension developed by Kuznetsov and co-workers \cite{KPLA2016,Kuz2018}.

In recent years there has been a growing interest in developing hyperchaotic models in higher dimensions. Constructing high-dimensional systems with multiple positive Lyapunov exponents while keeping the number of terms small and following the simplicity criteria proposed by Sprott \cite{10v} is an active research direction: 5D \cite{20v}, 6D \cite{21v,23v,25va} and 7D \cite{22v} hyperchaotic models have been reported, and simple models of this type have demonstrated potential in chaos control, synchronization and encryption \cite{7s,kopp2025}.

In a short editorial \cite{sprott2020}, Sprott asked whether new examples of chaos are still needed and answered by proposing the system
\begin{equation}\label{eq1}
\dot x=y,\qquad \dot y=-x-\operatorname{sgn}(z)\,y,\qquad \dot z=y^2-\exp(-x^2).
\end{equation}
System (\ref{eq1}) is remarkable in several respects. It is time-reversible and dissipative at the same time, it has no equilibrium points, and its strange multifractal attractor is hidden but has a basin that includes the whole of the three-dimensional space. The Lyapunov exponents are $(0.2280,\,0,\,-0.2480)$ and the Kaplan--Yorke dimension $D_{KY}=2.9194$ is much larger than the values slightly above 2 that are typical of 3D dissipative flows \cite{sprott2020}. Structurally, (\ref{eq1}) is a harmonic oscillator with a nonlinear damping that is switched by the variable $z$, which plays the role of a thermostat.

Sprott's system has stimulated several extensions. Neamah and Shukur \cite{neamah2023} proposed a related three-dimensional conservative chaotic system involving hyperbolic functions and used it for colour image encryption. Saghban and Shukur announced a hyperchaotic system based on Sprott's 2020 system \cite{danoc2024}, and Sagban and Shukur \cite{sagban2024} constructed a five-dimensional hyperchaotic system whose attractors are either hidden (no equilibria) or self-excited, with equilibria expressed through the Lambert $W$ function. Importantly, the authors of \cite{sagban2024} reported that all their attempts to extend Sprott's system to four dimensions led either to chaos or to hyperchaos with unbounded orbits. To the best of our knowledge, no six-dimensional extension of Sprott's 2020 system has been proposed so far.

The hyperchaotic extension \cite{sagban2024} retains the discontinuous signum function, which complicates both the numerical analysis (the switching instants have to be located accurately) and the hardware realization. In the present paper we replace $\operatorname{sgn}(z)$ by the smooth function $\tanh(kz)$, show that this replacement preserves time reversibility and the chaotic properties of (\ref{eq1}), and then extend the smooth system to a 6D hyperchaotic system with 13 terms. Besides the hyperbolic tangent (a nonlinearity widely used in Hopfield neural networks \cite{24v,25v}), the Gaussian function $\exp(-x_1^2)$ and the quadratic term of (\ref{eq1}), the new system contains two cubic nonlinearities, which feed back into the core oscillator. 6D chaotic systems involving cubic nonlinearities remain scarcely explored in the literature (see, for example, \cite{25va}). The additional variables are introduced in such a way that the new system has no equilibria for all parameter values, so that its attractors are hidden; at the same time its trajectories remain bounded on the attractor, in contrast with the unbounded 4D extensions mentioned in \cite{sagban2024}. Since the new system has no equilibria, we also analyse it in the framework of the theory of hidden attractors \cite{LK2013}: the attractors are localized analytically and by means of perpetual points, coexisting hidden attractors are revealed, and the Lyapunov dimension of the hyperchaotic attractor is estimated on the basis of finite-time Lyapunov exponents.

The manuscript is organized as follows. In Section~2 we discuss the smooth version of Sprott's system and derive the new 6D system. Section~3 is devoted to its dynamical analysis: basic properties, bifurcations and routes to chaos, Lyapunov spectrum and Kaplan--Yorke dimension, boundedness, sensitivity to initial conditions, basin of attraction, coexisting attractors and transient chaos, offset boosting control, time series, phase portraits, Poincar\'e sections and statistical tests of randomness. Section~4 is devoted to the hidden attractors of the system: their classification, analytical-numerical localization by the harmonic balance method and continuation, localization by perpetual points and coexisting hidden attractors, the finite-time Lyapunov dimension and hidden transient chaotic sets. In Section~5 we design an analog electronic circuit realizing the system and verify it by SPICE simulation. The Conclusions section summarizes the results.

\section{Mathematical model}

In this section we first show that the discontinuous system (\ref{eq1}) can be replaced by a smooth system that retains its essential properties: time reversibility, the absence of equilibria and a chaotic attractor with practically the same Lyapunov spectrum. Then the smooth system is extended to six dimensions. The new variables are introduced in two steps (a 5D and then a 6D system) in such a way that the extended systems remain free of equilibria and their trajectories stay bounded on the attractor.

\subsection{Smooth version of Sprott's 2020 system}

The discontinuity of $\operatorname{sgn}z$ in (\ref{eq1}) is removed by the replacement $\operatorname{sgn}z\to h(z)=\tanh(kz)$, $k>0$:
\begin{equation}\label{eq2}
\dot x_1=x_2,\qquad \dot x_2=-x_1-x_2\tanh(kx_3),\qquad \dot x_3=x_2^2-\exp(-x_1^2).
\end{equation}
For any odd function $h$, system (\ref{eq2}) is invariant under the transformation $(x_1,x_2,x_3,t)\mapsto(x_1,-x_2,-x_3,-t)$. Indeed, the functions $\tilde x_1(t)=x_1(-t)$, $\tilde x_2(t)=-x_2(-t)$, $\tilde x_3(t)=-x_3(-t)$ satisfy the same system, since $h(-\tilde x_3)=-h(\tilde x_3)$. Hence the smooth replacement preserves time reversibility. System (\ref{eq2}) also has no equilibria: $\dot x_1=0$ requires $x_2=0$, and then $\dot x_3=-\exp(-x_1^2)<0$.

All numerical integrations in this paper were performed with the classical fourth-order Runge--Kutta method with a fixed step $h=0.005$; the Lyapunov exponents were computed by the standard Benettin algorithm, i.e. by integrating the variational equations together with the system and performing Gram--Schmidt re-orthonormalization of the tangent vectors every 10 steps. Because the transition layer $|x_3|\lesssim 1/k$ of $\tanh(kx_3)$ is crossed in several integration steps, the smooth system can be integrated with a constant step without special treatment of switching events. For $k=120$ (step $h=0.002$) we obtain the Lyapunov spectrum $(0.225,\,0,\,-0.245)$, close to the values $(0.2280,\,0,\,-0.2480)$ of the discontinuous system \cite{sprott2020}; integrating the discontinuous system with a constant step instead misses the shifts of the switching instants and underestimates the largest exponent. The dependence on the steepness $k$ is as follows: for $k\approx 1$ the motion is quasi-periodic, for $k\approx2$--3 chaotic and quasi-periodic regimes alternate, from $k\approx 4$ on the motion is chaotic, and for $k\gtrsim 30$ the spectrum approaches the $\operatorname{sgn}z$ limit (the largest exponent equals $0.175$, $0.204$, $0.219$ and $0.225$ for $k=10$, 30, 60 and 120, respectively). In the rest of the paper we use $k=20$, for which the spectrum of (\ref{eq2}) is $(0.207,\,0,\,-0.233)$ and $D_{KY}=2.89$. This moderate steepness is convenient for an analog realization (Section~\ref{sec:circuit}).

\subsection{Construction of the 6D system}

A straightforward way of increasing the dimension is to add a linear feedback variable $x_4$ to (\ref{eq2}). The structure of (\ref{eq2}) imposes a restriction, however. If, for instance, $x_4$ is an integrator of $x_2$, $\dot x_4=x_2$, fed back into the equation for $x_2$, then $x_4-x_1$ is a first integral and the system remains effectively three-dimensional; other simple 4D extensions produce hyperchaos with unbounded orbits \cite{sagban2024}. We therefore introduce two new variables at once: the integrator $x_4$ of $x_2$, fed back into the second equation with gain $-a$, and the variable $x_5$, which is a first-order (low-pass filtered) response to the cubic product $x_1x_2x_4$ and is fed back into the first equation:
\begin{equation}\label{eq3}
\left\{
\begin{aligned}
\dot x_1 &= x_2+x_5\\
\dot x_2 &= -x_1-x_2\tanh(kx_3)-a x_4\\
\dot x_3 &= x_2^2-\exp(-x_1^2)\\
\dot x_4 &= x_2\\
\dot x_5 &= -x_5-x_1x_2x_4
\end{aligned}
\right.
\end{equation}
The 5D system (\ref{eq3}) has 10 terms. For $k=20$, $a=2$ and the initial conditions $x_i(0)=1$, its Lyapunov exponents are $(0.111,\,0.014,\,0,\,-0.158,\,-0.948)$, so that it is already hyperchaotic, with $D_{KY}\approx3.79$. Finally, a sixth variable $x_6$ is introduced in the same manner: it responds to the cubic product $x_1x_2x_3$ and is fed back into the equation of the ``thermostat'' variable $x_3$. This yields the new six-dimensional system
\begin{equation}\label{eq4}
\left\{
\begin{aligned}
\dot x_1 &= x_2+x_5\\
\dot x_2 &= -x_1-x_2\tanh(kx_3)-a x_4\\
\dot x_3 &= x_2^2-\exp(-x_1^2)-x_6\\
\dot x_4 &= x_2\\
\dot x_5 &= -x_5-x_1x_2x_4\\
\dot x_6 &= -x_6+x_1x_2x_3
\end{aligned}
\right.
\end{equation}
System (\ref{eq4}) contains 13 terms: eight linear terms and five nonlinear ones, namely the product $x_2\tanh(kx_3)$, the quadratic term $x_2^2$, the Gaussian function $\exp(-x_1^2)$ and two cubic nonlinearities $x_1x_2x_4$ and $x_1x_2x_3$. All coefficients except the control parameter $a$ are equal to $\pm1$; the steepness is fixed at $k=20$. In contrast with cascade-type extensions, in which the additional variables are merely driven by the core system, here every variable acts back on the core oscillator $(x_1,x_2,x_3)$: $x_4$ and $x_5$ through the first two equations and $x_6$ through the thermostat equation.

\section{Dynamical analysis}

In this section the dynamics of system (\ref{eq4}) is studied in detail. After its basic properties (Section~\ref{sec:basic}), we analyse the bifurcations and the routes to chaos and hyperchaos as the control parameter $a$ is varied, including hysteresis and coexisting attractors (Section~\ref{sec:bif}). The rest of the section is devoted to the hyperchaotic regime $a=2$: its Lyapunov spectrum and dimension (Section~\ref{sec:le}), boundedness (Section~\ref{sec:W}), sensitivity to initial conditions (Section~\ref{sec:sens}), basin of attraction and transient chaos (Section~\ref{sec:basin}), offset boosting control (Section~\ref{sec:offset}), time series, phase portraits and Poincar\'e sections (Sections~\ref{sec:ts} and \ref{sec:poinc}) and the statistical properties of the generated bit stream (Section~\ref{sec:nist}).

\subsection{Basic properties}\label{sec:basic}

\emph{Absence of equilibria.} Setting the right-hand sides of (\ref{eq4}) to zero, the fourth equation gives $x_2=0$; then the first one gives $x_5=0$ and the sixth one gives $x_6=x_1x_2x_3=0$. The third equation then reduces to $-\exp(-x_1^2)=0$, which has no solution. Hence system (\ref{eq4}) has no equilibrium points for any $a$ and $k$, all its attractors are hidden, and the Shil'nikov criterion cannot be used to explain its chaotic dynamics. The same argument applies to the 5D system (\ref{eq3}).

\emph{Symmetry.} System (\ref{eq4}) is invariant under the transformation
\begin{equation}\label{eq5}
S:\ (x_1,x_2,x_3,x_4,x_5,x_6)\rightarrow(-x_1,-x_2,x_3,-x_4,-x_5,x_6),
\end{equation}
so that every attractor is either symmetric with respect to the $(x_3,x_6)$ plane or has a symmetric twin.

\emph{Dissipativity.} The divergence of the vector field is
\begin{equation}\label{eq6}
\nabla\cdot\mathbf{F}=\sum_{i=1}^6\frac{\partial \dot x_i}{\partial x_i}=-2-\tanh(kx_3)\in(-3,-1),
\end{equation}
i.e. it is strictly negative everywhere and phase-space volumes contract at least as $e^{-t}$. In contrast with (\ref{eq1}) and (\ref{eq2}), the 6D system is not time-reversible: a reversible system must have a divergence that changes sign under the reversing involution, which is impossible for (\ref{eq6}). The sum of the Lyapunov exponents equals the time average $\langle\nabla\cdot\mathbf{F}\rangle=-2-\langle\tanh(kx_3)\rangle$ along the trajectory; this relation is used below as a consistency check.

\subsection{Bifurcations and routes to chaos}\label{sec:bif}

\begin{figure}[H]
\centering
\includegraphics[width=\textwidth]{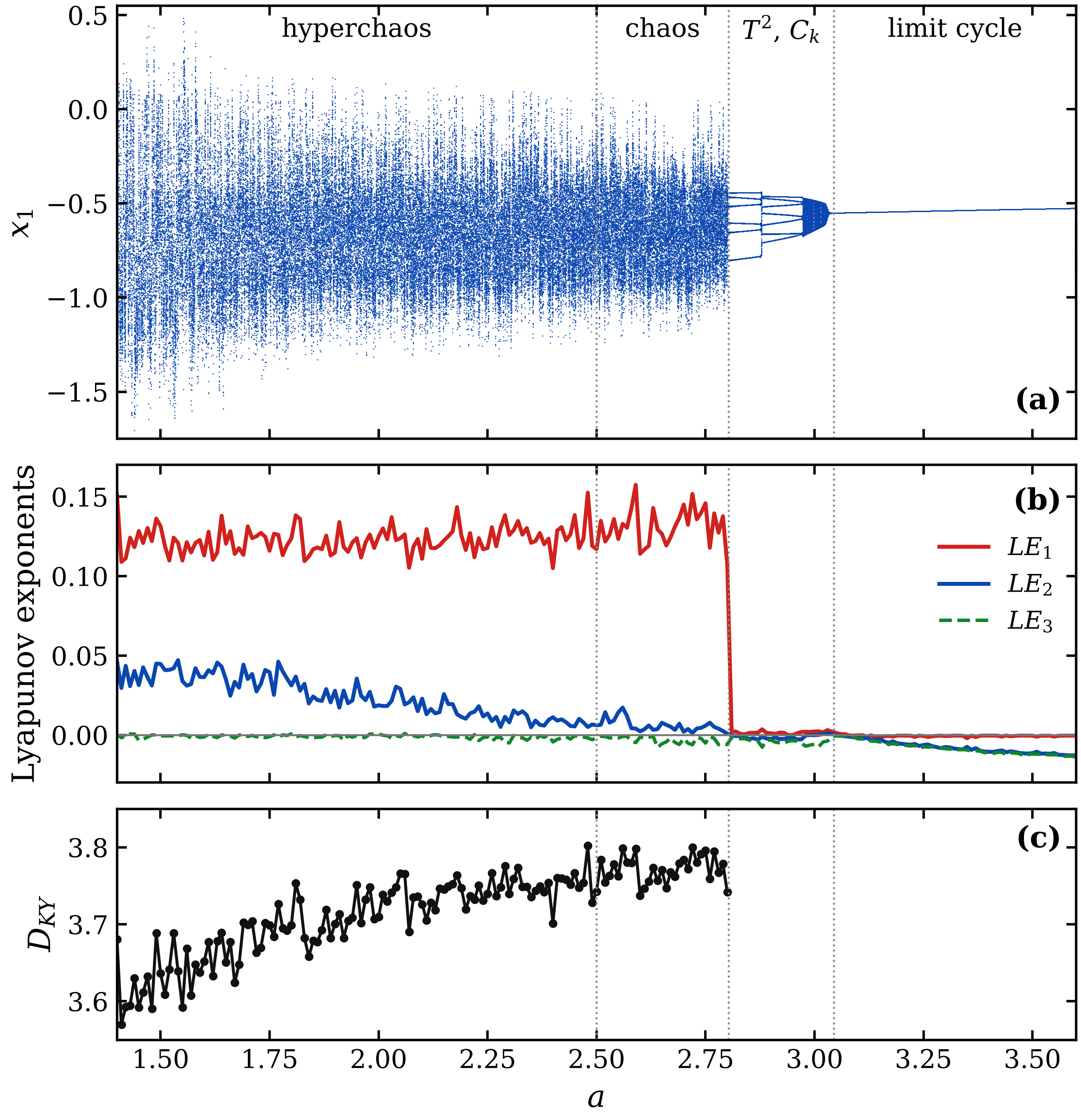}
\caption{Bifurcation analysis of system (\ref{eq4}) by parameter continuation with decreasing $a$: (a) bifurcation diagram of $x_1$ versus $a$; (b) the three largest Lyapunov exponents; (c) Kaplan--Yorke dimension of the chaotic and hyperchaotic attractors. Dotted lines mark $a=2.5$ (onset of hyperchaos), $a_{SN}=2.803$ (hard transition to chaos) and $a_{NS}=3.045$ (Neimark--Sacker bifurcation); $T^2$ denotes the torus and $C_k$ the resonant cycles.}\label{fg1}
\end{figure}

\begin{figure}[H]
\centering
\includegraphics[width=\textwidth]{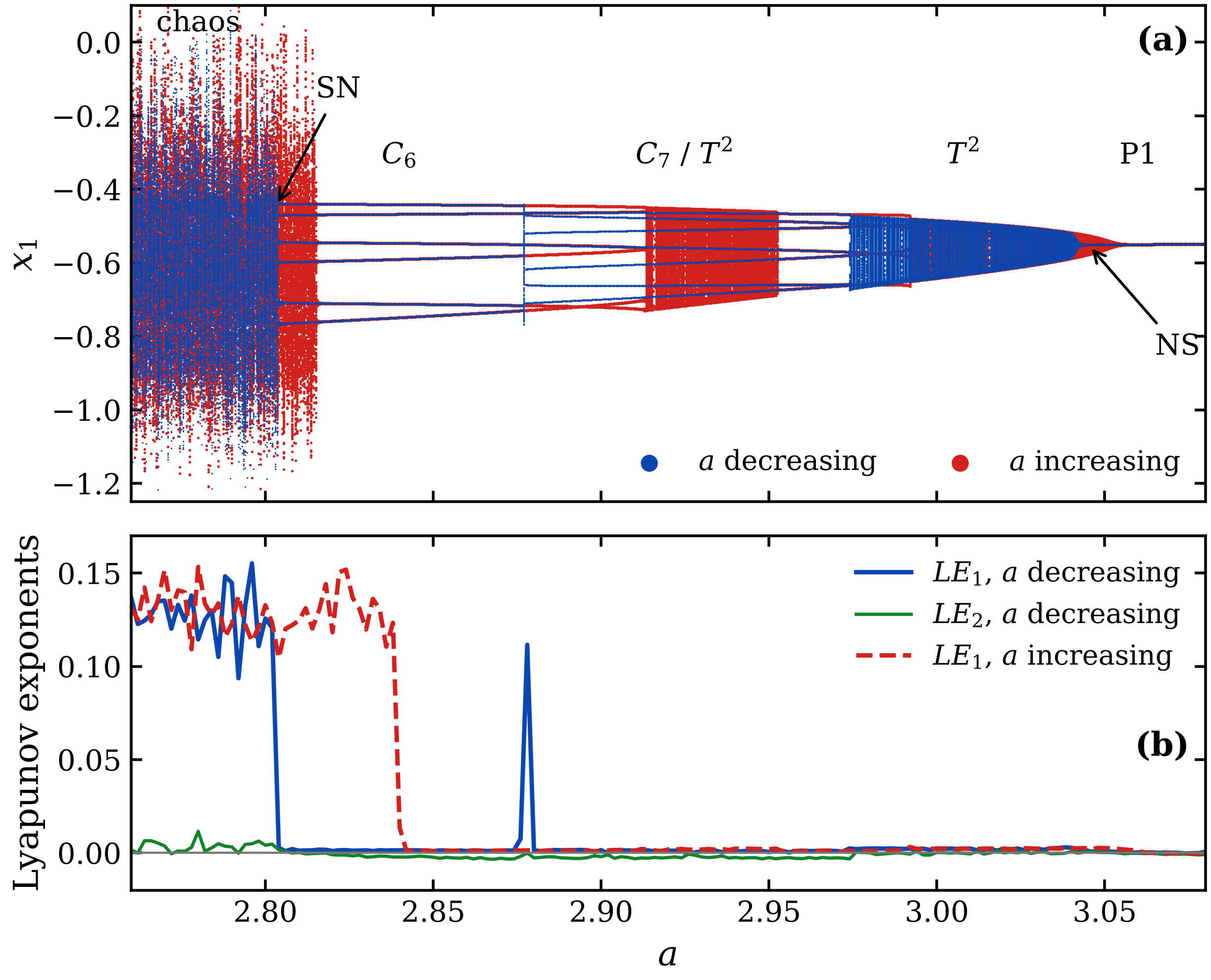}
\caption{Enlarged view of the transition region: (a) bifurcation diagram of $x_1$ versus $a$ for decreasing (blue) and increasing (red) $a$, showing hysteresis; NS -- Neimark--Sacker bifurcation of the limit cycle P1, SN -- saddle-node bifurcation of the resonant cycle $C_6$; (b) $LE_1$ and $LE_2$ for decreasing $a$ and $LE_1$ for increasing $a$.}\label{fg2}
\end{figure}

\begin{figure}[H]
\centering
\includegraphics[width=\textwidth]{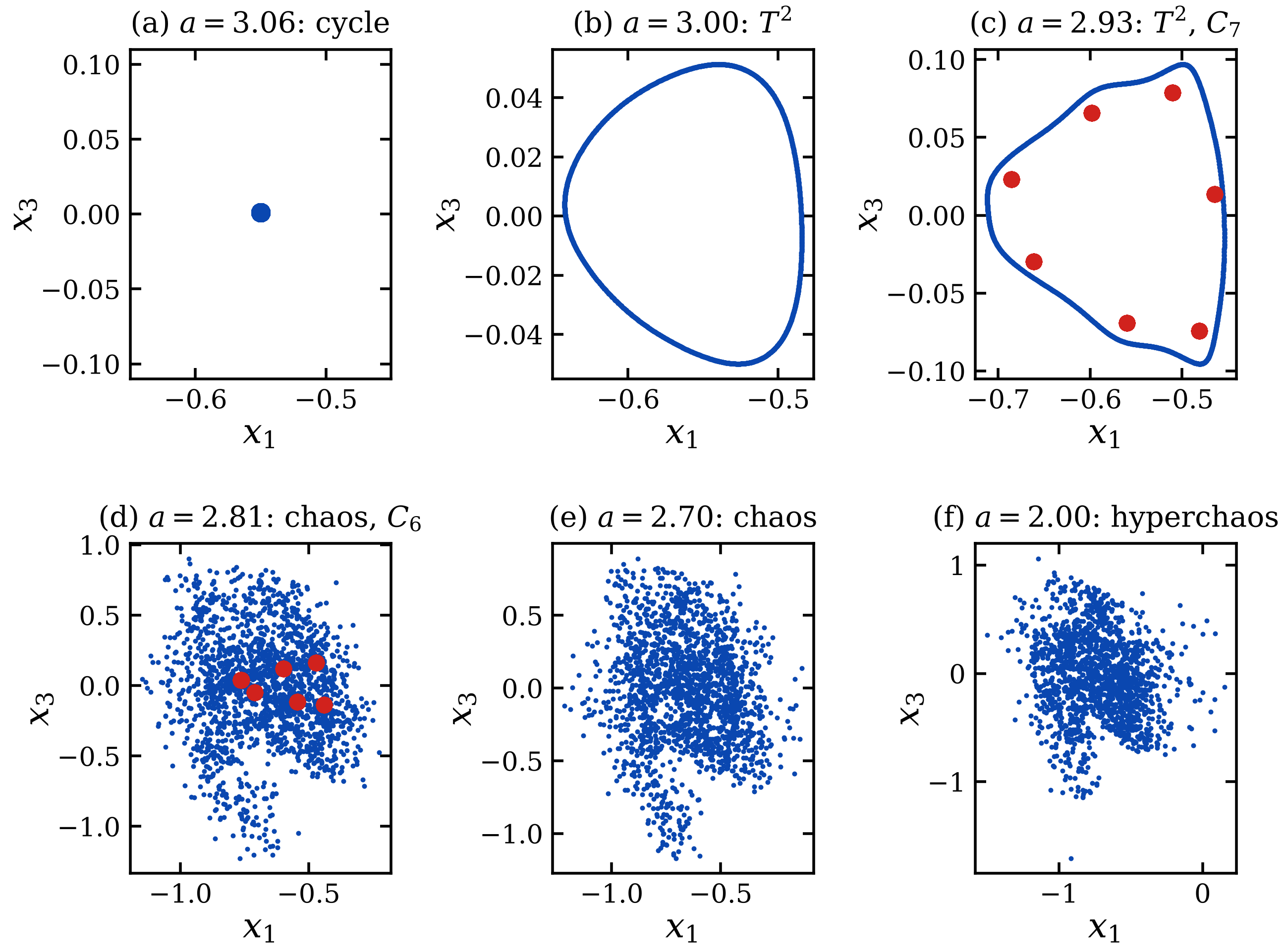}
\caption{Poincar\'e sections $x_2=0$, $\dot x_2>0$ in the $(x_1,x_3)$ plane illustrating the route to chaos: (a) limit cycle, $a=3.06$; (b) torus, $a=3.00$; (c) coexisting torus (blue) and resonant cycle $C_7$ (red), $a=2.93$; (d) coexisting chaotic set (blue) and cycle $C_6$ (red), $a=2.81$; (e) chaos, $a=2.70$; (f) hyperchaos, $a=2.00$.}\label{fg3}
\end{figure}

To follow the evolution of the attractor as the control parameter changes, the bifurcation diagram was computed by parameter continuation: $a$ was decreased from 3.6 to 1.4 in steps $\Delta a=0.002$, and each run started from the final state of the previous one (a transient of 300 time units was discarded and the next 400 time units were recorded). At $a=3.6$ the integration was started from the initial conditions
\begin{equation}\label{eq7}
\mathbf{B}_0=(1,\,1,\,1,\,1,\,1,\,1).
\end{equation}
The bifurcation diagram (Fig.~\ref{fg1}(a)) shows the successive minima of $x_1$ (the values of $x_1$ at the instants when $x_2$ changes its sign from negative to positive) for each value of $a$; it is shown together with the three largest Lyapunov exponents computed along the same continuation path ($\Delta a=0.01$, transient 300, averaging time 2500), Fig.~\ref{fg1}(b), and the Kaplan--Yorke dimension of the chaotic attractors, Fig.~\ref{fg1}(c). The transition region is enlarged in Fig.~\ref{fg2}, and Poincar\'e sections of typical attractors are shown in Fig.~\ref{fg3}. All attractors found are symmetric with respect to the transformation (\ref{eq5}); therefore the symmetric initial conditions $S\mathbf{B}_0$ lead to the same diagrams and are not shown.

Reading the diagrams from right to left, i.e. with decreasing $a$, we obtain the following scenario of the onset and development of chaos.

\begin{enumerate}
\item \emph{Limit cycle.} For $a\gtrsim3.05$ the attractor is a stable limit cycle, which gives a single branch in the bifurcation diagram and a single point in the Poincar\'e section $x_2=0$, $\dot x_2>0$ (Fig.~\ref{fg3}(a)); the largest Lyapunov exponent is zero and all others are negative.
\item \emph{Birth of a torus.} At $a_{NS}\approx3.045$ the limit cycle loses stability in a Neimark--Sacker (torus) bifurcation: the point in the section is replaced by a closed invariant curve whose size grows continuously from zero as $a$ decreases (Figs.~\ref{fg2}(a) and \ref{fg3}(b)), which is typical of a supercritical bifurcation. For $2.974\lesssim a\lesssim3.045$ the motion is quasi-periodic on a two-dimensional torus $T^2$ (two zero Lyapunov exponents, see Table~\ref{tab1} for $a=3$), interrupted by narrow resonance windows (Arnold tongues) in which the motion on the torus is periodic.
\item \emph{Phase locking.} At $a\approx2.974$ the motion locks into a wide resonance: a stable cycle $C_7$, which crosses the section at seven points (Fig.~\ref{fg3}(c)), exists for $2.877\lesssim a\lesssim2.974$. It is followed by the cycle $C_6$ with six points in the section for $2.803\lesssim a\lesssim2.877$; near $a\approx2.877$ the cycles $C_7$ and $C_6$ coexist, and the switch from one to the other passes through a short chaotic transient, which produces the isolated spike of $LE_1$ in Fig.~\ref{fg2}(b). Runs from perturbed initial states for $2.872\le a\le2.880$ end on $C_6$ or $C_7$ within $5000$ time units, so this spike does not indicate a chaotic window.
\item \emph{Hard transition to chaos.} As $a$ approaches $a_{SN}\approx2.803$ from above, the largest non-zero Lyapunov exponent of the cycle $C_6$ tends to zero ($-0.0022$, $-0.0012$ and $-0.0001$ at $a=2.840$, 2.824 and 2.808), i.e. one of its Floquet multipliers approaches $+1$. This indicates a saddle-node (fold) bifurcation in which $C_6$ merges with an unstable cycle and disappears. For $a<a_{SN}$ the trajectory jumps to a chaotic attractor, and $LE_1$ jumps from zero to about $0.1$ (Fig.~\ref{fg2}(b)). A saddle-node bifurcation of a cycle is also the starting point of type-I intermittency, in which long laminar phases near the former cycle are interrupted by irregular chaotic bursts \cite{PM80}. The transition is therefore hard (catastrophic) rather than gradual: there is no cascade of period doublings, and we did not observe the recurrent laminar phases characteristic of type-I intermittency; after leaving the vicinity of the former cycle the trajectory remains on the chaotic attractor.
\item \emph{Chaos.} For $2.5\lesssim a<a_{SN}$ the attractor is chaotic with one positive Lyapunov exponent $LE_1\approx0.11$--$0.15$; the second exponent is small ($LE_2\lesssim0.006$), and $D_{KY}\approx3.74$--$3.78$ (Fig.~\ref{fg3}(e)).
\item \emph{Hyperchaos.} With a further decrease of $a$, the second exponent grows smoothly and becomes clearly positive ($LE_2>0.01$) for $a\lesssim2.4$--$2.5$, reaching about $0.045$ near $a\approx1.5$, while $LE_1$ stays in the range $0.11$--$0.15$ (Figs.~\ref{fg1}(b) and \ref{fg3}(f)). The transition from chaos to hyperchaos is thus gradual and is not accompanied by visible changes in the bifurcation diagram. At the same time $D_{KY}$ decreases from about $3.78$ to $3.6$, because the fourth exponent becomes more negative.
\item \emph{Escape.} For $a\lesssim1.35$ the trajectories leave any bounded region after a chaotic transient (at $a=1.3$ the escape occurs at $t\approx5.4\times10^4$).
\end{enumerate}

Thus, with decreasing $a$, system (\ref{eq4}) follows the torus-breakdown route to chaos: limit cycle $\to$ torus (supercritical Neimark--Sacker bifurcation) $\to$ resonant cycles on the torus (phase locking) $\to$ hard transition to chaos when the resonant cycle disappears; hyperchaos then develops from chaos through a smooth growth of the second Lyapunov exponent.

\emph{Hysteresis and coexisting attractors.} The transitions in the interval $2.8<a<3.06$ are accompanied by hysteresis, which is revealed by repeating the continuation with increasing $a$ starting from the chaotic attractor at $a=2.76$ (red points in Fig.~\ref{fg2}). Two kinds of coexisting attractors were found.
(i) In the interval $2.913\lesssim a\lesssim2.95$ the continuation with increasing $a$ stays on the torus, whereas the continuation with decreasing $a$ gives the resonant cycle $C_7$. For $a=2.93$ both attractors were followed for $10^5$ and $2\times10^4$ time units, respectively, without any change, so that the torus and the cycle coexist (Fig.~\ref{fg3}(c)); a similar coexistence is observed near $2.975\lesssim a\lesssim2.99$.
(ii) With increasing $a$, chaotic motion persists beyond $a_{SN}$ up to $a\approx2.84$ and coexists with the cycle $C_6$ (Fig.~\ref{fg3}(d)). For $a\gtrsim2.82$, however, this chaotic motion is transient: after a random time of 600 to 6900 oscillation periods (up to about $2.5\times10^4$ time units) the trajectory settles on $C_6$. This indicates that close to $a_{SN}$ the chaotic attractor is destroyed in a crisis and turns into a long-lived chaotic saddle, which is responsible for the apparent hysteresis loop of the chaotic branch in Fig.~\ref{fg2}.

Representative Lyapunov spectra, computed from the initial conditions $\mathbf{B}_0$ with long transients, are collected in Table~\ref{tab1}; they confirm the above classification of the regimes.

\begin{table}[H]
\centering
\caption{Lyapunov exponents of system (\ref{eq4}) for different values of $a$ ($k=20$, initial conditions $\mathbf{B}_0$, transient 5000, averaging time $2\times10^4$; for $a=2$ the values of Eq.~(\ref{eq8}) are given). For $a<2$ the hyperchaotic set is weakly leaky (see Section~\ref{sec:basin}).}
\label{tab1}
\footnotesize
\setlength{\tabcolsep}{4pt}
\begin{tabular}{llcl}
\toprule
$a$ & $(LE_1,\,LE_2,\,LE_3,\,LE_4,\,LE_5,\,LE_6)$ & Signs & Behavior\\
\midrule
1.4 & $(0.1131,\,0.0322,\,-0.0006,\,-0.2562,\,-0.8983,\,-0.9630)$ & $(+,+,0,-,-,-)$ & Hyperchaotic\\
1.6 & $(0.1163,\,0.0372,\,-0.0001,\,-0.2431,\,-0.9114,\,-0.9592)$ & $(+,+,0,-,-,-)$ & Hyperchaotic\\
1.8 & $(0.1203,\,0.0316,\,-0.0002,\,-0.2202,\,-0.9221,\,-0.9645)$ & $(+,+,0,-,-,-)$ & Hyperchaotic\\
2 & $(0.1233,\,0.0231,\,-0.0001,\,-0.1993,\,-0.9312,\,-0.9662)$ & $(+,+,0,-,-,-)$ & Hyperchaotic\\
2.2 & $(0.1200,\,0.0147,\,0.0000,\,-0.1819,\,-0.9334,\,-0.9709)$ & $(+,+,0,-,-,-)$ & Hyperchaotic\\
2.5 & $(0.1342,\,0.0046,\,-0.0004,\,-0.1802,\,-0.9403,\,-0.9745)$ & $(+,0,0,-,-,-)$ & Chaotic\\
2.8 & $(0.1312,\,0.0017,\,-0.0021,\,-0.1696,\,-0.9470,\,-0.9782)$ & $(+,0,0,-,-,-)$ & Chaotic\\
2.9 & $(0.0001,\,-0.0040,\,-0.0044,\,-0.0301,\,-0.9481,\,-1.0039)$ & $(0,-,-,-,-,-)$ & Periodic\\
3 & $(0.0002,\,0.0000,\,-0.0048,\,-0.0385,\,-0.9405,\,-1.0098)$ & $(0,0,-,-,-,-)$ & Quasi-periodic\\
3.5 & $(-0.0001,\,-0.0119,\,-0.0119,\,-0.0191,\,-0.9421,\,-1.0096)$ & $(0,-,-,-,-,-)$ & Periodic\\
4.5 & $(-0.0001,\,-0.0066,\,-0.0167,\,-0.0167,\,-0.9499,\,-1.0057)$ & $(0,-,-,-,-,-)$ & Periodic\\
\bottomrule
\end{tabular}
\end{table}

\subsection{Lyapunov spectrum and Kaplan--Yorke dimension at \texorpdfstring{$a=2$}{a=2}}\label{sec:le}

\begin{figure}[H]
\centering
\includegraphics[width=\textwidth]{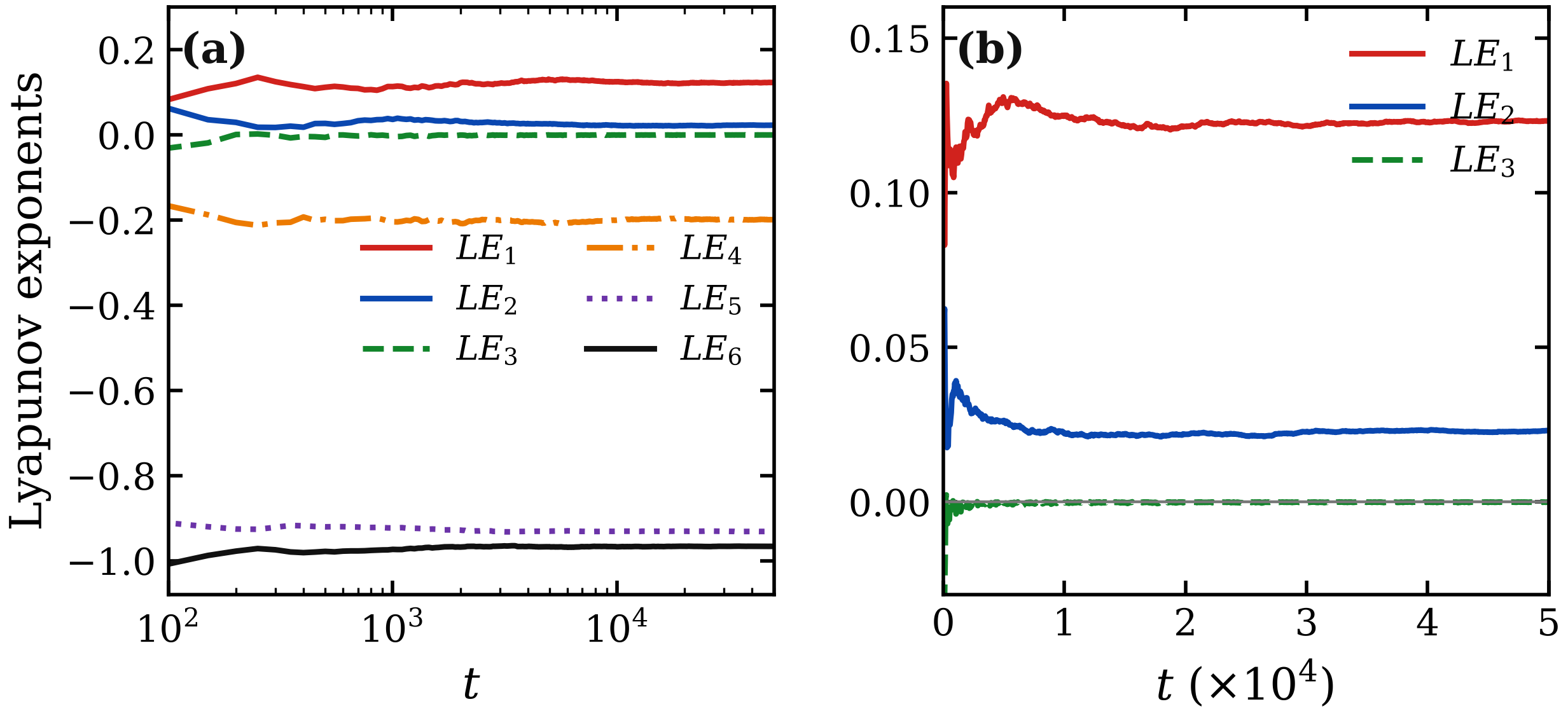}
\caption{Convergence of the Lyapunov exponents of system (\ref{eq4}) for $a=2$: (a) full spectrum (logarithmic time axis); (b) the three largest exponents, showing two positive exponents and one zero exponent.}\label{fgconv}
\end{figure}

In what follows we concentrate on the hyperchaotic regime $a=2$. With the initial conditions (\ref{eq7}), a transient of $10^3$ and an averaging time of $5\times10^4$, the Lyapunov spectrum is
\begin{equation}\label{eq8}
\begin{aligned}
&LE_1=0.1233,\quad LE_2=0.0231,\quad LE_3=-0.0001\approx0,\\
&LE_4=-0.1993,\quad LE_5=-0.9312,\quad LE_6=-0.9662.
\end{aligned}
\end{equation}
The convergence of the exponents is shown in Fig.~\ref{fgconv}. Repeating the computation with the halved step $h=0.0025$ gives $LE_1=0.1279$, $LE_2=0.0189$, i.e. the exponents are reproducible within about $\pm0.005$. The presence of two positive exponents confirms that system (\ref{eq4}) is hyperchaotic. The sum of the exponents is $\sum_{i=1}^6 LE_i=-1.9503$, in agreement with the time average of the divergence (\ref{eq6}) along the same trajectory, $-2-\langle\tanh(kx_3)\rangle=-1.9512$ \cite{6s}. The Kaplan--Yorke dimension is
\begin{equation}\label{eq9}
D_{KY}=\xi+\frac{1}{|LE_{\xi+1}|}\sum_{i=1}^{\xi} LE_i=3+\frac{0.1463}{0.1993}\approx 3.734,
\end{equation}
where $\xi=3$ is the largest integer for which $\sum_{i=1}^{\xi}LE_i\ge0$. The Kaplan--Yorke dimension of the 6D system is thus considerably larger than that of the 3D system (\ref{eq2}), $D_{KY}=2.89$.

\subsection{Energy-like function and boundedness}\label{sec:W}

\begin{figure}[H]
\centering
\includegraphics[width=\textwidth]{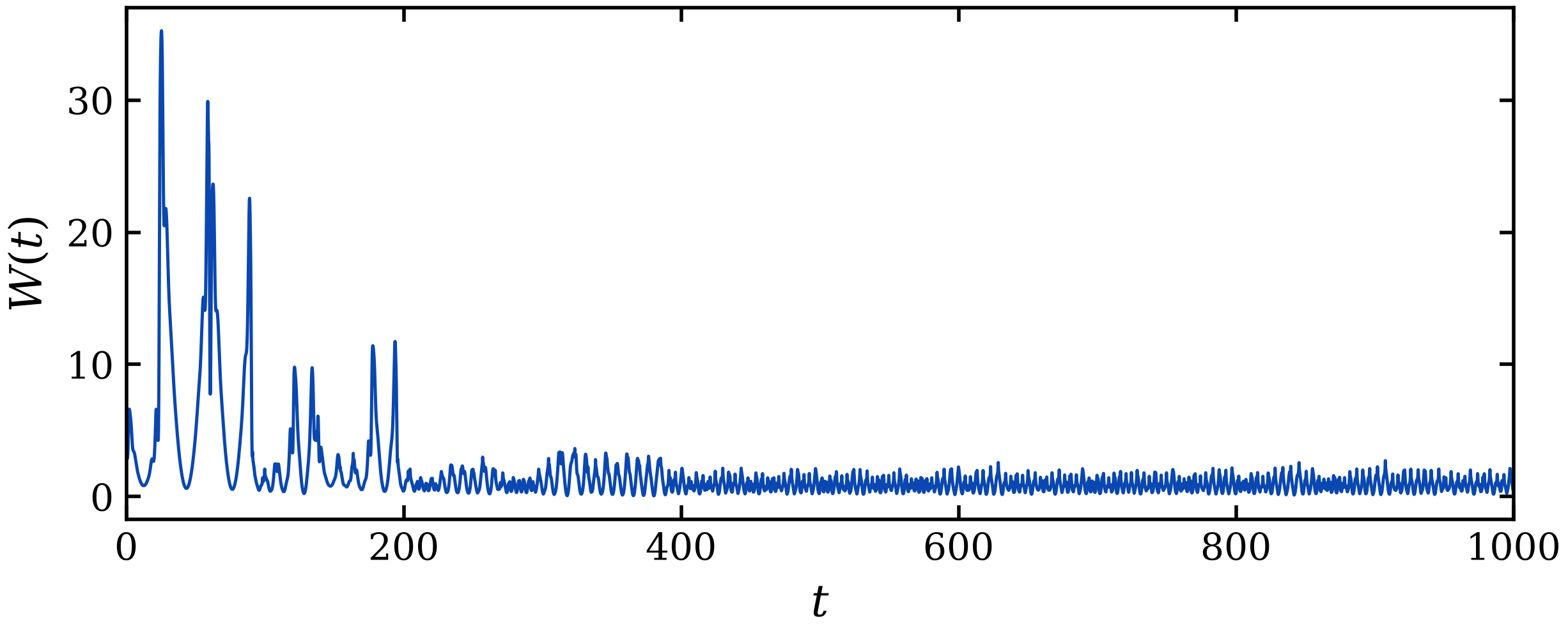}
\caption{Evolution of the energy-like function $W(t)$ (\ref{eq10}) along the hyperchaotic trajectory for $a=2$, $\mathbf{x}(0)=\mathbf{B}_0$.}\label{fg4}
\end{figure}

Since system (\ref{eq4}) has no equilibria, linearization techniques cannot be applied and global arguments are needed. Consider the positive definite energy-like function
\begin{equation}\label{eq10}
W(\mathbf{x})=\frac12\left(x_1^2+x_2^2+x_3^2+a\,x_4^2+x_5^2+x_6^2\right),
\end{equation}
in which the weight $a$ of $x_4^2$ is chosen so that the linear coupling between $x_2$ and $x_4$ cancels. Along the trajectories of (\ref{eq4}),
\begin{equation}\label{eq11}
\dot W=-x_2^2\tanh(kx_3)-x_5^2-x_6^2+x_1x_5-x_3x_6+x_3\left(x_2^2-e^{-x_1^2}\right)-x_1x_2x_4x_5+x_1x_2x_3x_6 .
\end{equation}
The first three terms are dissipative (the first one only for $x_3>0$; for $x_3<0$ it pumps energy into the oscillator, as in Sprott's original system), while the cubic and quartic cross terms are not sign-definite. Therefore $\dot W$ is not negative outside a compact set, and the quadratic function (\ref{eq10}) does not provide a global trapping region. This is not a deficiency of the estimate: as shown in Section~\ref{sec:basin}, there are initial conditions whose trajectories escape to infinity, so that system (\ref{eq4}) is \emph{not} globally bounded, even though its volume contracts uniformly according to (\ref{eq6}). Boundedness of the hyperchaotic attractor itself was verified numerically. Figure~\ref{fg4} shows $W(t)$ along the trajectory starting from $\mathbf{B}_0$ for $a=2$: after an initial transient with $W\le 35$, the function stays within $W<3.7$ with mean value $\langle W\rangle\approx 0.97$. Moreover, $24$ trajectories started near $\mathbf{B}_0$ ($|\delta x_i|\sim10^{-3}$) remained on the attractor for $10^6$ time units each.

\subsection{Sensitivity to initial conditions}\label{sec:sens}

\begin{figure}[H]
\centering
\includegraphics[width=\textwidth]{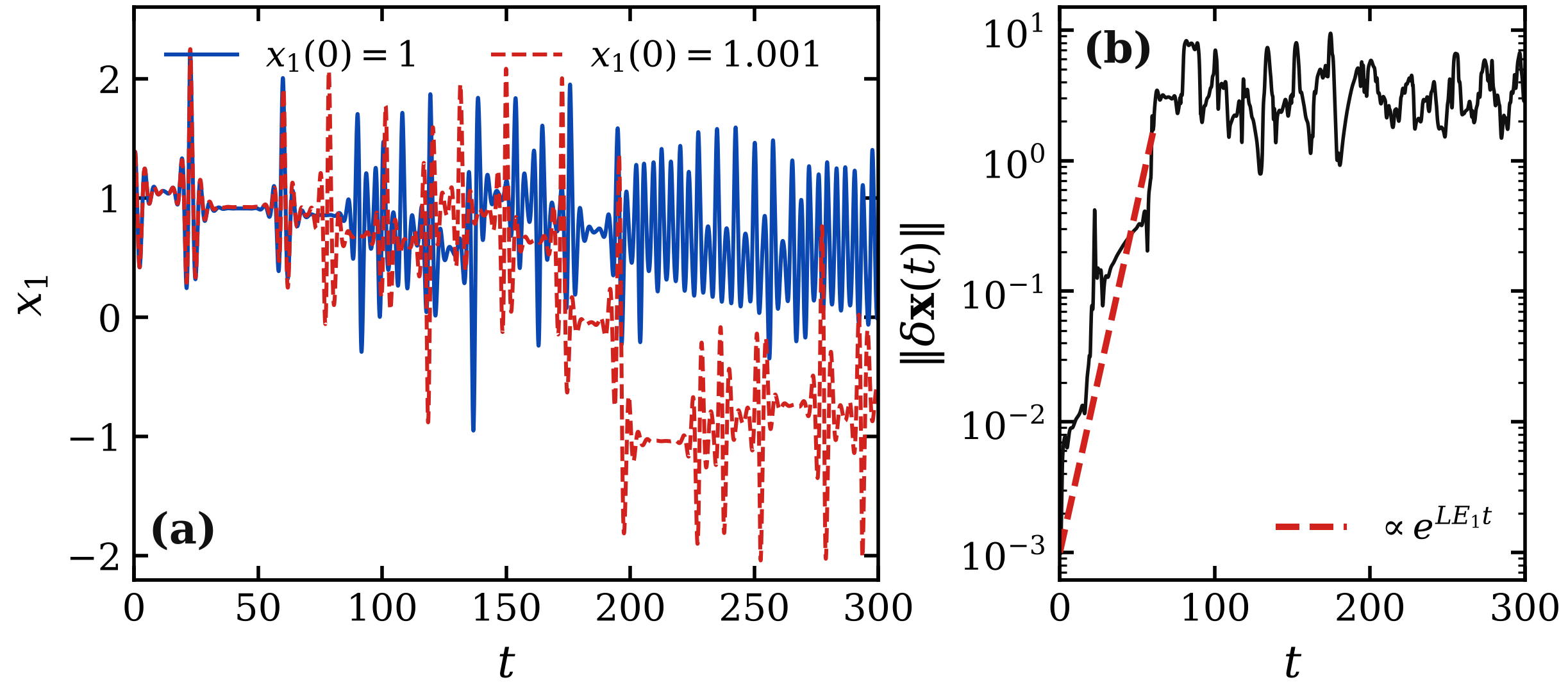}
\caption{Sensitivity of system (\ref{eq4}) to initial conditions ($a=2$): (a) $x_1(t)$ for $x_1(0)=1$ (solid) and $x_1(0)=1.001$ (dashed); (b) distance between the two trajectories in phase space.}\label{fg5}
\end{figure}

A hallmark of hyperchaotic dynamics is the fast amplification of small uncertainties in the initial conditions. For two trajectories $\mathbf{x}(t)$ and $\mathbf{x}^*(t)$ starting from slightly different states, the deviation $\delta\mathbf{x}(t)=\mathbf{x}(t)-\mathbf{x}^*(t)$ grows on average as $\|\delta\mathbf{x}(t)\|\sim\|\delta\mathbf{x}(0)\|\,e^{LE_1 t}$ until it saturates at the size of the attractor; the second positive exponent $LE_2$ provides an additional independent expanding direction. Figure~\ref{fg5}(a) shows $x_1(t)$ for $x_1(0)=1$ and $x_1(0)=1.001$ (the other initial values are equal to 1); the trajectories stay close initially, but separate after $t\approx 57$, when $\|\delta\mathbf{x}\|$ exceeds $0.5$. Figure~\ref{fg5}(b) shows the growth of $\|\delta\mathbf{x}(t)\|$, which follows the exponential law with rate $LE_1$ on average and saturates at $t\approx60$. The corresponding predictability horizon $LE_1^{-1}\ln(\Delta/\|\delta\mathbf{x}(0)\|)\approx50$ (for $\Delta\sim0.5$) is consistent with this observation.

\subsection{Basin of attraction and transient chaos}\label{sec:basin}

\begin{figure}[H]
\centering
\includegraphics[width=\textwidth]{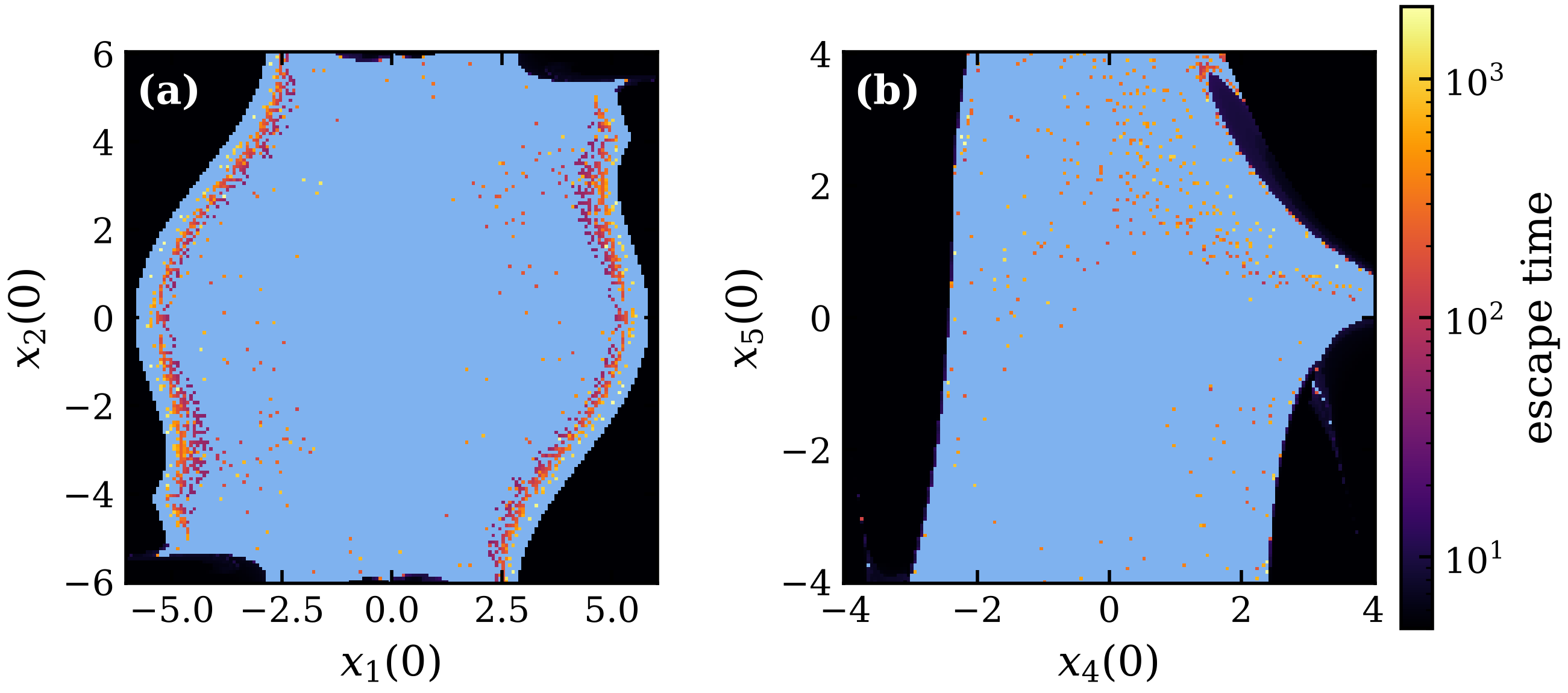}
\caption{Cross-sections of the basin of attraction of the hyperchaotic attractor for $a=2$: (a) plane $(x_1(0),x_2(0))$ with $x_3(0)=\dots=x_6(0)=0$; (b) plane $(x_4(0),x_5(0))$ with $x_1(0)=x_2(0)=x_3(0)=1$, $x_6(0)=0$. Light blue -- initial conditions leading to the attractor; other colours -- escape to infinity, the colour showing the escape time (logarithmic scale). Grid $160\times160$, integration time 2000.}\label{fg6}
\end{figure}

Since system (\ref{eq4}) has no equilibria, its attractors can be located only by trying initial conditions in different regions of phase space. Figure~\ref{fg6} shows two cross-sections of the basin of attraction of the hyperchaotic attractor for $a=2$, computed on $160\times160$ grids with the integration time 2000: (a) the plane $(x_1(0),x_2(0))$ with $x_3(0)=\dots=x_6(0)=0$ and (b) the plane $(x_4(0),x_5(0))$ with $x_1(0)=x_2(0)=x_3(0)=1$, $x_6(0)=0$. Initial conditions leading to the attractor are shown in light blue, and the colour of the other points shows the time after which the trajectory escapes to infinity. The basin is a bounded region: 26\% and 37\% of the initial conditions in the two squares escape, most of them within a few time units (black). The boundary of the basin, however, is not smooth. In panel (a) the basin is bordered by two curved bands at $|x_1(0)|\approx2.5$--$5.5$, in which initial conditions leading to the attractor and initial conditions escaping after long times ($10^2$--$10^3$) are finely interleaved; isolated escaping points are also scattered inside the basin, mainly in its outer part and, in panel (b), in the upper right part of the basin. Such interleaving, with escape times that vary strongly between neighbouring initial conditions, indicates a fractal basin boundary and the presence of a chaotic saddle, near which the trajectories wander for a long time before they either reach the attractor or escape. The degree of this final-state uncertainty can be quantified by the basin entropy \cite{DWS22,DWS23}. A collection of typical basin structures, including the basins of hidden attractors, is given in \cite{W25}.
In the central part $|x_1(0)|,|x_2(0)|<2$ of panel (a) all initial conditions lead to the attractor. Thus, at $a=2$ the hidden hyperchaotic attractor coexists with unbounded solutions; coexisting attractors at other values of $a$ (a torus and a cycle, a chaotic set and a cycle) were discussed in Section~\ref{sec:bif}.

The escape mechanism also limits the robustness of the hyperchaotic regime for smaller values of $a$. For $a=1.6$ and $a=1.8$ we observed rare escapes of trajectories that had stayed on the chaotic set for a long time (for $a=1.6$, two of 25 trajectories escaped, one of them after $t\approx9\times10^5$), i.e. the hyperchaotic set is weakly ``leaky''. No escapes were observed for $a=2$ and $a=2.2$ in 24 and 12 runs of $10^6$ time units, respectively; this is one of the reasons for choosing $a=2$ as the working point. Note, however, that the initial conditions $\mathbf{B}_0$ themselves lie close to the escape region: during the initial transient the trajectory makes several large excursions (see Fig.~\ref{fg4}), and 2 of the 400 perturbed initial conditions used in Section~\ref{sec:nist} escaped at $t<500$, before reaching the attractor.

\begin{figure}[H]
\centering
\includegraphics[width=\textwidth]{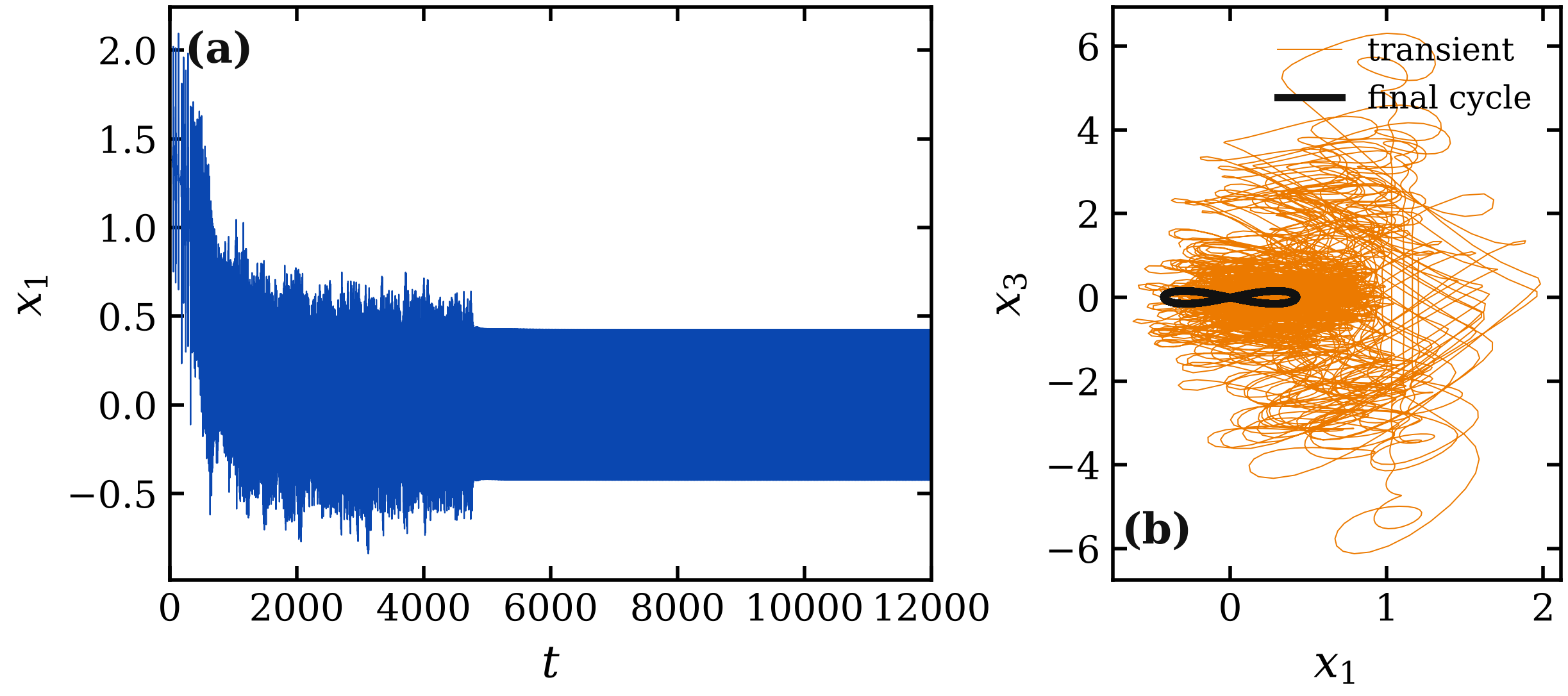}
\caption{Transient chaos in system (\ref{eq4}) for $a=7$: (a) time series $x_1(t)$; (b) projection of the transient (orange) and of the final limit cycle (black) onto the $(x_1,x_3)$ plane.}\label{fg7}
\end{figure}

Another manifestation of the rich dynamics of system (\ref{eq4}) is transient chaos. For larger values of $a$, chaotic-looking motion can persist for thousands of time units before the trajectory settles on a periodic orbit. An example for $a=7$ is shown in Fig.~\ref{fg7}: the trajectory from $\mathbf{B}_0$ wanders chaotically for about $4800$ time units and then converges to a symmetric limit cycle. Such long transients must be taken into account when bifurcation diagrams are computed: with short transients, the regular windows can be mistaken for chaotic ones.

\subsection{Offset boosting control}\label{sec:offset}

\begin{figure}[H]
\centering
\includegraphics[width=\textwidth]{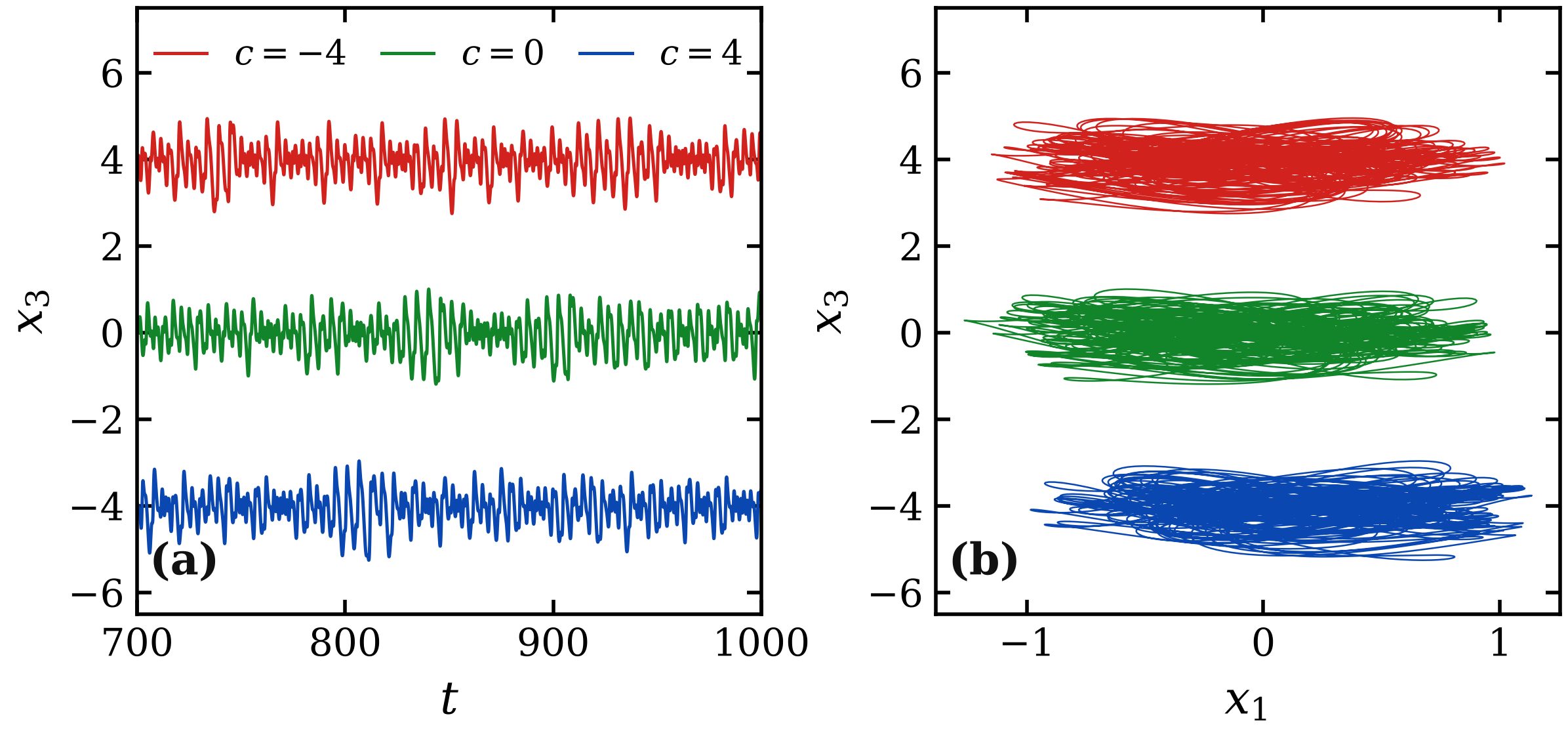}
\caption{Offset boosting control of system (\ref{eq4}) for $a=2$ and $c=-4$ (red), $c=0$ (green), $c=4$ (blue): (a) time series of $x_3$; (b) projections of the hyperchaotic attractor onto the $(x_1,x_3)$ plane.}\label{fg8}
\end{figure}

Offset boosting is a convenient way to shift a chaotic signal in a desired direction without changing its dynamics. A variable is suitable for this purpose if it does not appear in its own equation. In system (\ref{eq4}) this holds for $x_3$: it enters only the second and the sixth equations. Substituting $x_3\to x_3+c$ in these equations,
\begin{equation}\label{eq12}
\dot x_2=-x_1-x_2\tanh\big(k(x_3+c)\big)-ax_4,\qquad \dot x_6=-x_6+x_1x_2(x_3+c),
\end{equation}
and leaving the other equations unchanged, we obtain a system whose solutions are related to those of (\ref{eq4}) by $x_3\to x_3-c$. Hence the attractor is shifted along the $x_3$ axis by $-c$, while its Lyapunov spectrum and all other characteristics remain the same. Figure~\ref{fg8} illustrates this for $c=-4$, $0$ and $4$: the mean value of $x_3$ changes from $3.95$ to $-0.04$ and $-4.05$, respectively, and the bipolar signal $x_3(t)$ becomes unipolar (positive for $c=-4$ and negative for $c=4$). Note that the three trajectories in Fig.~\ref{fg8} are exact shifts of each other only up to $t\approx300$; afterwards rounding errors are amplified chaotically and the trajectories decorrelate, while remaining on the same (shifted) attractor. In the same way, the attractor can be shifted along the $x_4$ axis by the substitution $x_4\to x_4+d$ in the second and fifth equations. In the circuit of Section~\ref{sec:circuit} the offset $c$ is realized by a DC voltage added to $U_3$ at the inputs of the hyperbolic tangent block and of the multiplier forming $U_1U_2U_3$.

\subsection{Time series and phase portraits}\label{sec:ts}

\begin{figure}[H]
\centering
\includegraphics[width=\textwidth]{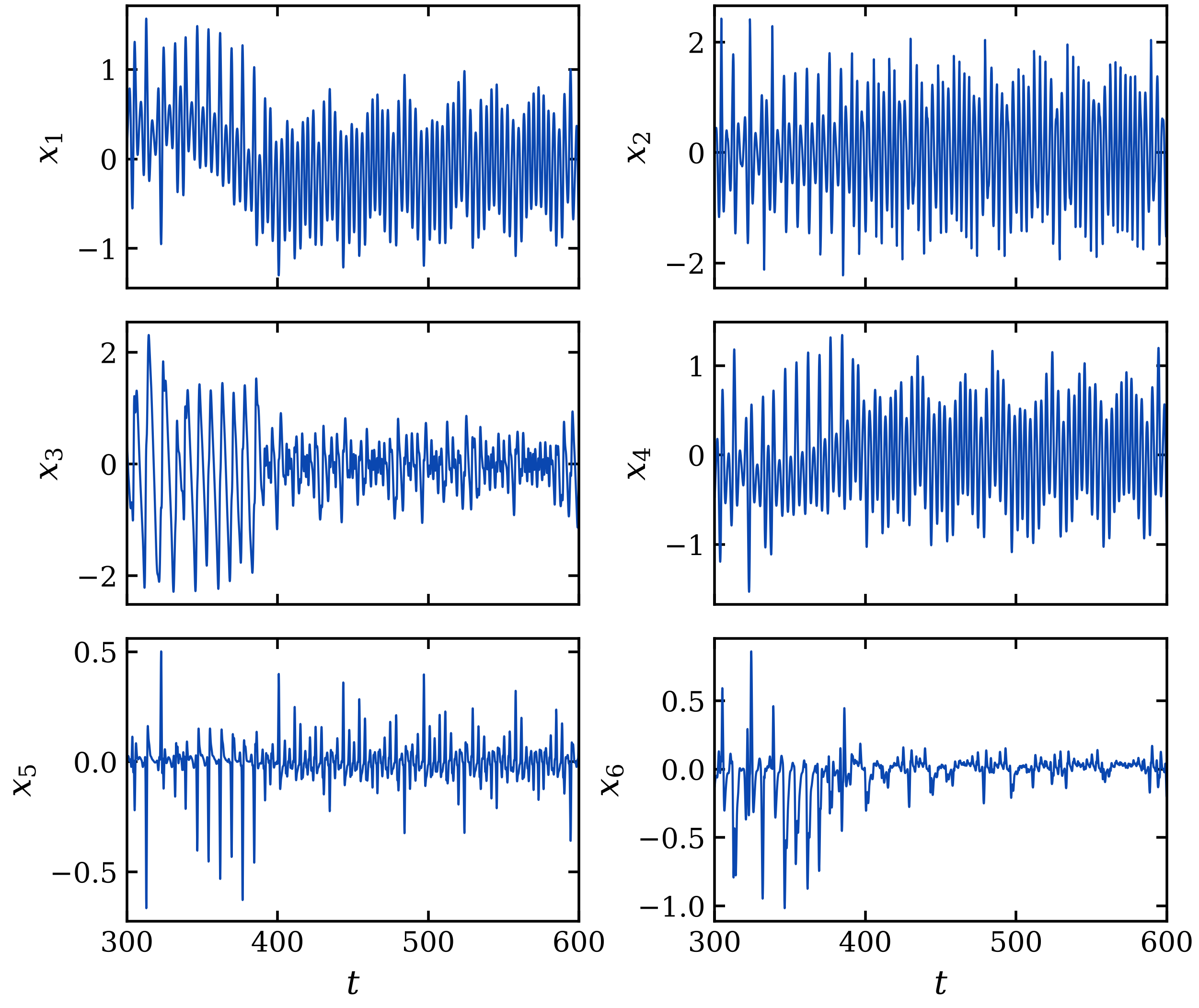}
\caption{Time series of the state variables of the 6D hyperchaotic system (\ref{eq4}) for $a=2$.}\label{fg9}
\end{figure}

The time series of all six variables in the hyperchaotic regime $a=2$ are presented in Fig.~\ref{fg9}. They are irregular and aperiodic. The variables $x_1$, $x_2$, $x_4$ oscillate with a dominant period $T\approx3.61$, close to the value $2\pi/\sqrt{1+a}=3.63$ obtained from the harmonic core $\ddot x_1\approx-(1+a)x_1$ (since $x_4\approx x_1$ when $x_5$ is small), and their amplitude is modulated chaotically by the thermostat variable $x_3$. The variables $x_5$ and $x_6$, which are driven by the cubic products, have smaller amplitudes and a pronounced intermittent (bursting) character.

\begin{figure}[H]
\centering
\includegraphics[width=\textwidth]{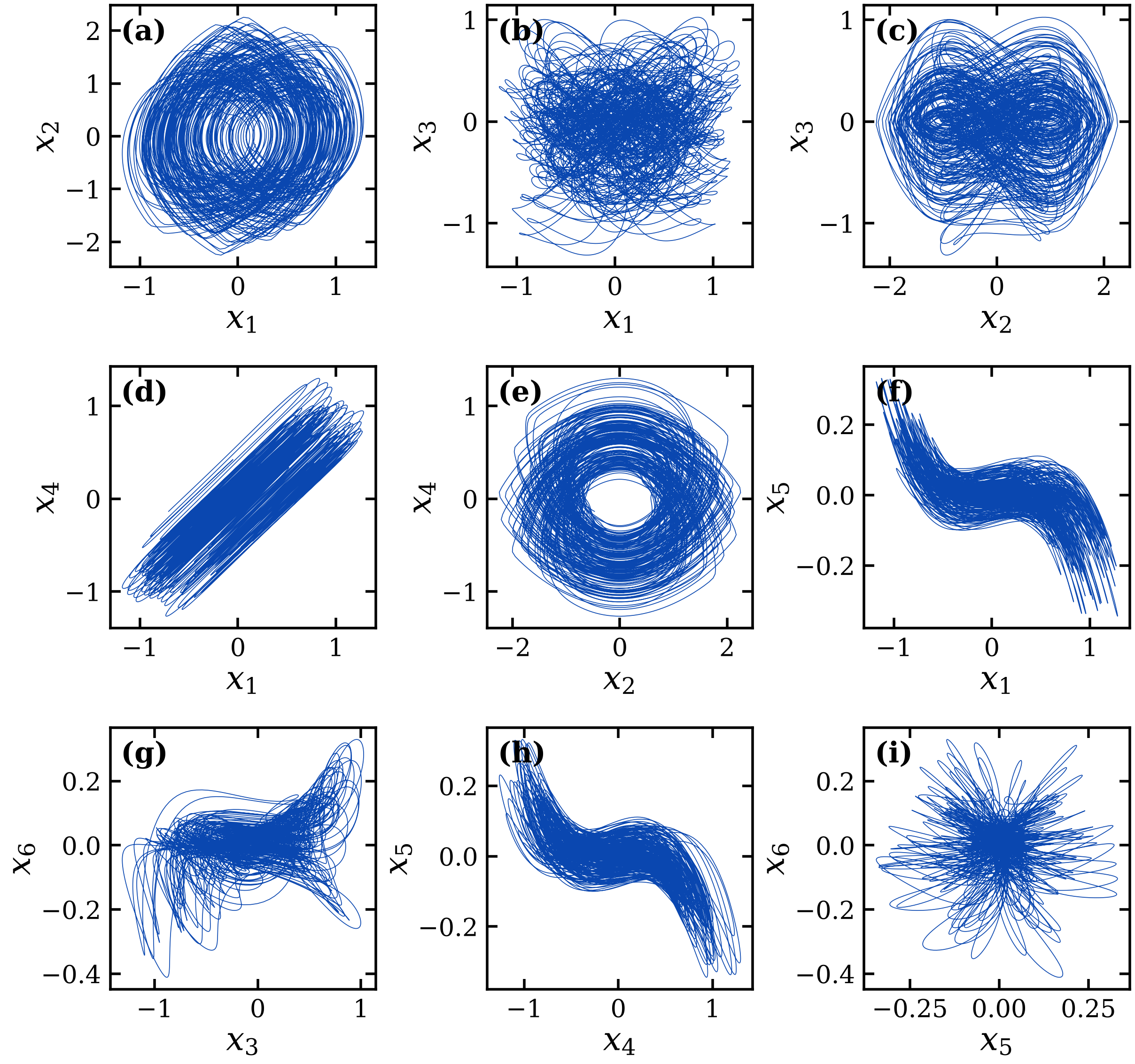}
\caption{Phase portraits of the hyperchaotic attractor of system (\ref{eq4}) for $a=2$ in different planes $(x_i,x_j)$.}\label{fg10}
\end{figure}

Projections of the hyperchaotic attractor onto nine coordinate planes are shown in Fig.~\ref{fg10}. On the attractor (after the initial transient), the variables lie within $x_1\in[-1.3,1.3]$, $x_2\in[-2.3,2.3]$, $x_3\in[-1.4,1.1]$, $x_4\in[-1.3,1.3]$, $|x_5|<0.5$ and $|x_6|<0.5$, with rare bursts of $x_3$ and $x_6$ beyond these values. Since all amplitudes are of order unity, no amplitude rescaling is needed for the circuit realization.

\subsection{Poincar\'e sections}\label{sec:poinc}

\begin{figure}[H]
\centering
\includegraphics[width=\textwidth]{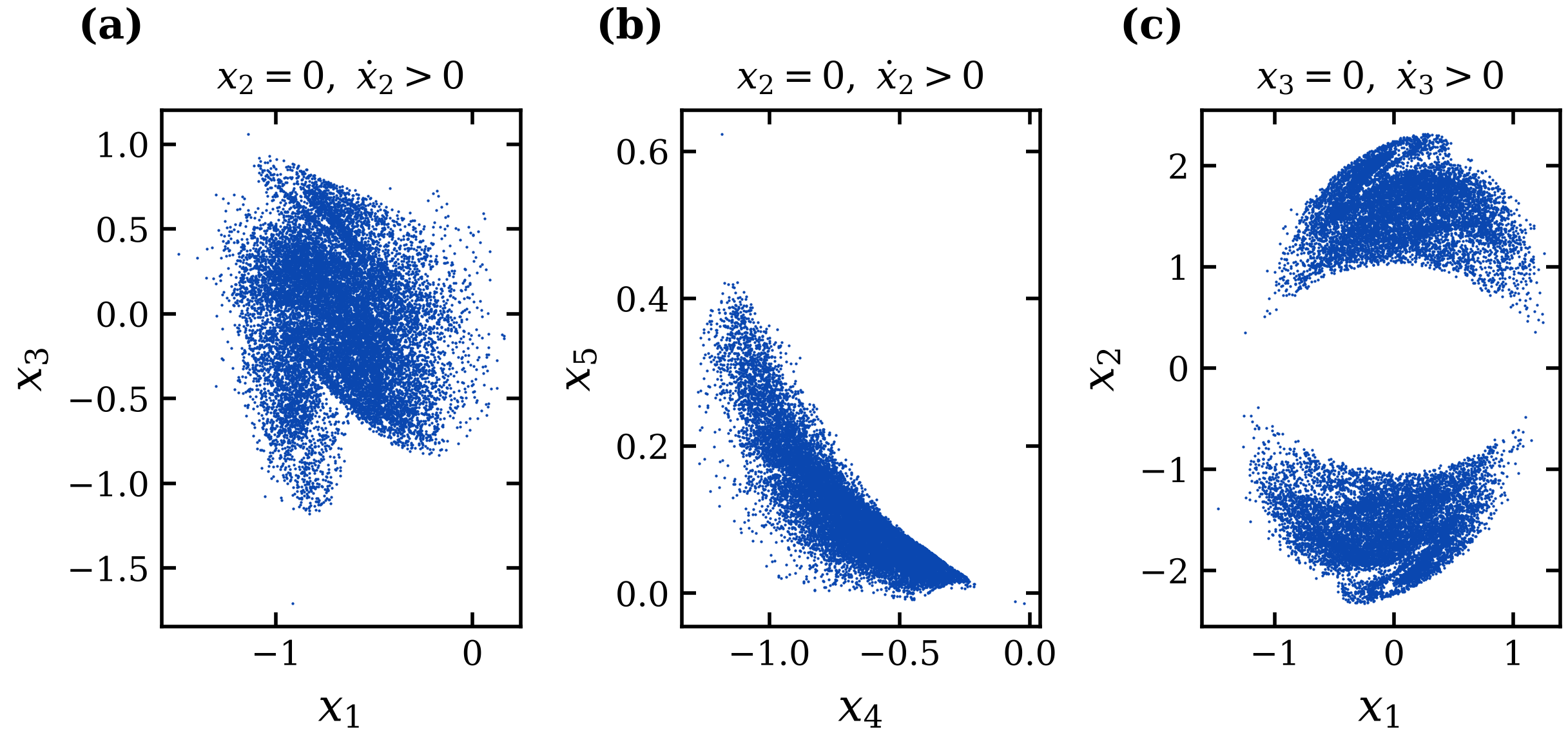}
\caption{Poincar\'e sections of the hyperchaotic attractor of system (\ref{eq4}) for $a=2$: (a), (b) section $x_2=0$, $\dot x_2>0$; (c) section $x_3=0$, $\dot x_3>0$.}\label{fg11}
\end{figure}

Poincar\'e sections give a lower-dimensional view of the attractor structure. Figure~\ref{fg11} shows three sections of the hyperchaotic attractor for $a=2$, computed from a trajectory of length $6\times10^4$. Panels (a) and (b) correspond to the hyperplane $x_2=0$ crossed with $\dot x_2>0$, i.e. to the maxima of $-x_1$ along the harmonic-like oscillation: the points fill extended two-dimensional regions with a layered structure in the $(x_1,x_3)$ projection and a narrow curved band in the $(x_4,x_5)$ projection, which reflects the strong correlation between $x_5$ and the cubic product $x_1x_2x_4$ driving it. Panel (c) shows the section $x_3=0$, $\dot x_3>0$, i.e. the instants when the damping $x_2\tanh(kx_3)$ switches from pumping to dissipation; the points form two symmetric folded sheets located at $|x_2|\gtrsim1$, as required by $\dot x_3=x_2^2-\exp(-x_1^2)-x_6>0$. The irregular, non-curve-like distribution of the points in all sections confirms the high-dimensional (hyperchaotic) nature of the attractor.

\subsection{Statistical tests of randomness}\label{sec:nist}

To assess the randomness of the sequences produced by the hyperchaotic system (\ref{eq4}), the trajectory for $a=2$ was sampled with the interval $\Delta t=0.1$ after a transient of $10^3$ time units, and one bit was extracted from each sample $t_n$ as
\begin{equation}\label{eq13}
b_n=\pi\big(x_1(t_n)\big)\oplus\pi\big(x_2(t_n)\big)\oplus\pi\big(x_4(t_n)\big),\qquad \pi(x)=\lfloor10^8|x|\rfloor \bmod 2 .
\end{equation}
The statistical test suite NIST SP~800-22 (Rev.~1a) of the US National Institute of Standards and Technology was applied with its default parameters to sequences of $10^6$ bits. We used our own implementation of the fifteen tests; before applying it to the chaotic data, it was checked on the first $10^6$ binary digits of $e$, for which it reproduces all reference P-values given in Appendix~B of the NIST SP~800-22 document (e.g. 0.953749 for the frequency test, 0.110434 for the overlapping template test and 0.826335 for the linear complexity test). A sequence passes a test if the P-value exceeds $\alpha=0.01$.

The third column of Table~\ref{tab2} lists the P-values for the sequence started from $\mathbf{B}_0$; it passes all fifteen tests (for the random excursion tests, which require at least 500 zero-crossing cycles of the cumulative sum, this sequence has $J=1352$ cycles, and the minimum P-value over all states is given). Following the NIST methodology for assessing a generator rather than a single sequence, we also tested $m=200$ sequences of $10^6$ bits started from randomly perturbed initial conditions ($|\delta x_i(0)|\sim10^{-3}$). The last two columns of Table~\ref{tab2} give the number of sequences that passed each test and the P-value of the $\chi^2$ test of uniformity of the P-values. For all fifteen tests the proportion of passing sequences exceeds the minimum acceptable value $0.99-3\sqrt{0.99\cdot0.01/m}=0.969$, and all uniformity P-values exceed the threshold $10^{-4}$. The random excursion tests were applicable to $122$ of the $m$ sequences; for these tests the table gives the smallest proportion and the smallest uniformity P-value over the 8 (respectively 18) states. All 26 states pass the uniformity test, and all states except one ($x=-1$ of the variant test, 117/122 against the threshold $0.963$) pass the proportion test; one marginal deviation among the 41 proportions evaluated is within the number expected by chance. We note that a simpler extraction rule using only $x_1$, $x_2$ and the digit $10^{-6}$ produced a slight but systematic excess of failures in the non-overlapping template test (7 failures in 198 sequences), which motivated the use of three variables and a deeper digit in (\ref{eq13}). Overall, the bit stream generated by the hyperchaotic system has good statistical properties, which makes it suitable for random number generation and secure communication applications.

\begin{table}[H]
\caption{Results of the NIST SP~800-22 tests for the bit sequences (\ref{eq13}) ($10^6$ bits each): P-values for the sequence started from $\mathbf{B}_0$, number of passing sequences and uniformity P-value for $m=200$ sequences. For the random excursion tests the minimum over states is given.}
\label{tab2}
\centering
\footnotesize
\setlength{\tabcolsep}{4pt}
\begin{tabular}{clccc}
\toprule
\textbf{No.} & \textbf{Test} & \textbf{P-value ($\mathbf{B}_0$)} & \textbf{Passed} & \textbf{Uniformity P}\\
\midrule
1 & Frequency (monobit) & 0.7025 & 196/200 & 0.4012\\
2 & Block frequency ($M=128$) & 0.8722 & 195/200 & 0.2757\\
3 & Runs & 0.5132 & 200/200 & 0.3669\\
4 & Longest run of ones in a block & 0.0947 & 196/200 & 0.7096\\
5 & Binary matrix rank & 0.9886 & 197/200 & 0.1672\\
6 & Discrete Fourier transform & 0.9488 & 200/200 & 0.6890\\
7 & Non-overlapping template ($B=0^81$) & 0.2892 & 198/200 & 0.6787\\
8 & Overlapping template ($m=9$) & 0.7327 & 199/200 & 0.7096\\
9 & Maurer's universal statistical ($L=7$) & 0.8288 & 198/200 & 0.2023\\
10 & Linear complexity ($M=500$) & 0.1849 & 198/200 & 0.7981\\
11 & Serial ($m=16$), $P_1$ & 0.9114 & 196/200 & 0.1767\\
 & Serial ($m=16$), $P_2$ & 0.8933 & 197/200 & 0.6683\\
12 & Approximate entropy ($m=10$) & 0.9384 & 196/200 & 0.0966\\
13 & Cumulative sums (forward) & 0.8324 & 195/200 & 0.0734\\
 & Cumulative sums (backward) & 0.7355 & 197/200 & 0.8906\\
14 & Random excursions (8 states) & 0.0901 (min) & $\ge 119/122$ & $\ge0.0597$\\
15 & Random excursions variant (18 states) & 0.1428 (min) & $\ge 117/122$ & $\ge0.1038$\\
\bottomrule
\end{tabular}
\end{table}

\section{Hidden attractors: classification, localization and Lyapunov dimension}\label{sec:hidden}

In this section the dynamics of system (\ref{eq4}) is examined in the framework of the theory of hidden attractors developed by Leonov and Kuznetsov \cite{LK2013,Dud2016}. We discuss the classification of the attractors (Section~\ref{sec:class}), localize the attractors analytically by the harmonic balance method and numerical continuation (Section~\ref{sec:hb}), use perpetual points to localize the hyperchaotic attractor and to reveal coexisting hidden attractors (Section~\ref{sec:pp}), estimate the Lyapunov dimension of the hyperchaotic attractor with the help of finite-time Lyapunov exponents (Section~\ref{sec:ld}) and discuss hidden transient chaotic sets (Section~\ref{sec:transient}).

\subsection{Self-excited and hidden attractors}\label{sec:class}

Following \cite{LK2013}, an attractor is called \emph{self-excited} if its basin of attraction intersects every open neighbourhood of an equilibrium; otherwise it is called \emph{hidden}. A self-excited attractor can be visualized by a standard computational procedure: a trajectory started from a point of the unstable manifold of an unstable equilibrium reaches the attractor after a transient. For a hidden attractor no such procedure exists, and special analytical-numerical methods are needed for its localization \cite{LK2013,Dud2016}. Typical examples of systems with hidden attractors are systems without equilibria, systems with only stable equilibria and systems with lines of equilibria.

Since system (\ref{eq4}) has no equilibria for any $a$ and $k$ (Section~\ref{sec:basic}), \emph{all} its attractors are hidden: the limit cycle for $a>a_{NS}$, the torus, the resonant cycles, and the chaotic and hyperchaotic attractors of Section~\ref{sec:bif}. In particular, the periodic attractors are hidden oscillations in the sense of \cite{LK2013}. The equilibrium equations of (\ref{eq4}) reduce to $\exp(-x_1^2)=0$, which has no solutions even for complex $x_1$. Therefore system (\ref{eq4}) also has no complex fixed points, and its attractors are hidden in the stricter sense of Pham et al.\ \cite{Pham2014}, who suggested that attractors which can be reached from neighbourhoods of complex fixed points should not be called hidden. The definition of self-excited and hidden attractors can also be considered with respect to other objects that can be found effectively and used to start a transient process, for example perpetual points \cite{Prasad2015,DudPLA2015}, complex equilibria \cite{Pham2014} or periodic orbits. Such a generalized localization is considered in Section~\ref{sec:pp}. Finally, the basin of attraction of the hyperchaotic attractor (Fig.~\ref{fg6}) coexists with a set of initial conditions leading to unbounded solutions, so that the hyperchaotic attractor is a hidden attractor in a multistable system in which one of the coexisting ``states'' is infinity.

\subsection{Analytical-numerical localization: harmonic balance and continuation}\label{sec:hb}

The analytical-numerical localization procedure of Leonov and Kuznetsov \cite{LK2013,Chen2017} consists in constructing a path in the parameter space of the system such that, at the starting point of the path, the attractor can be approximated analytically (usually by the harmonic balance or describing function method), and then following the attractor numerically along the path. For system (\ref{eq4}) the natural path is given by the control parameter $a$ itself: for $a>a_{NS}$ the attractor is a limit cycle close to a harmonic oscillation, which can be approximated analytically.

For $k=20$ the transition layer of $\tanh(kx_3)$ is thin, and we replace $\tanh(kx_3)$ by $\operatorname{sgn}x_3$. The variables $x_5$ and $x_6$ are driven by cubic products and are small on the cycle (for example, $|x_5|<0.047$ for $a=3.5$); neglecting them, we obtain $\dot x_4=\dot x_1$, so that $x_4=x_1$ for the symmetric cycle. We look for a solution in the form
\begin{equation}\label{eq15}
x_1=x_4=A\cos\theta,\qquad x_2=-A\omega\sin\theta,\qquad x_3=z_0-Z\sin2\theta,\qquad \theta=\omega t,
\end{equation}
where the second harmonic in $x_3$ is dictated by the third equation of (\ref{eq4}), whose right-hand side $x_2^2-\exp(-x_1^2)$ has the period $\pi$ in $\theta$. For $z_0=0$ and $Z>0$ we have $\operatorname{sgn}x_3=-\operatorname{sgn}(\sin2\theta)$, and the damping term in the second equation, $-x_2\operatorname{sgn}x_3=-A\omega\sin\theta\,\operatorname{sgn}(\sin2\theta)$, has the first harmonic $-(2/\pi)A\omega\cos\theta$. Its $\sin\theta$ component vanishes, i.e. the switched damping does no work over a period (this holds only for $z_0=0$; for $z_0\neq0$ the switching is asymmetric and the energy of the oscillation either grows or decays). Balancing the $\cos\theta$ terms in the second equation gives $\omega^2-(2/\pi)\omega-(1+a)=0$, i.e.
\begin{equation}\label{eq16}
\omega=\frac1\pi+\sqrt{\frac{1}{\pi^2}+1+a}\,,\qquad T=\frac{2\pi}{\omega}.
\end{equation}
The amplitude follows from the third equation: the mean value of $\dot x_3$ over a period must vanish. Using the expansion $\exp(-A^2\cos^2\theta)=e^{-A^2/2}\big[I_0(A^2/2)-2I_1(A^2/2)\cos2\theta+\dots\big]$, where $I_n$ are the modified Bessel functions, we obtain the amplitude equation and the amplitude of $x_3$:
\begin{equation}\label{eq17}
\frac{A^2\omega^2}{2}=e^{-A^2/2}I_0\!\left(\frac{A^2}{2}\right),\qquad Z=\frac{G}{2\omega},\quad G=\frac{A^2\omega^2}{2}-2e^{-A^2/2}I_1\!\left(\frac{A^2}{2}\right).
\end{equation}
For all $a$ considered $G>0$, so that the assumption $Z>0$ is consistent. Note that the frequency (\ref{eq16}) is higher than the frequency $\sqrt{1+a}$ of the linear core: the switched damping acts as an additional restoring force.

\begin{figure}[H]
\centering
\includegraphics[width=0.82\textwidth]{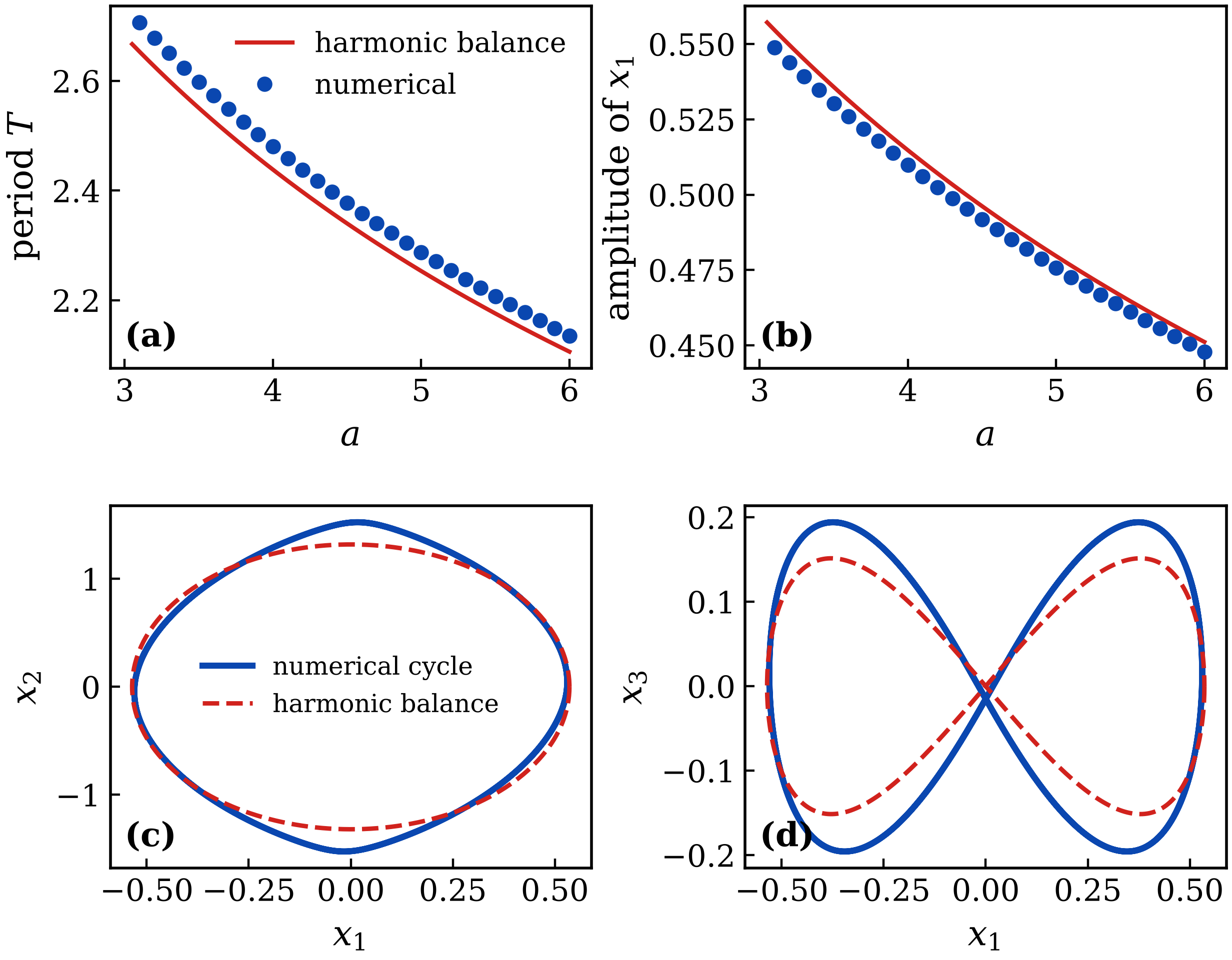}
\caption{Harmonic balance approximation of the limit cycle of system (\ref{eq4}): (a) period and (b) amplitude of $x_1$ versus $a$, formulas (\ref{eq16}), (\ref{eq17}) (lines) and numerical results (dots); (c), (d) projections of the numerically computed cycle (solid) and of the harmonic balance solution (\ref{eq15}) (dashed) for $a=3.5$.}\label{fghb}
\end{figure}

The comparison with the numerically computed cycle is shown in Fig.~\ref{fghb}. For $3.1\le a\le6$ the harmonic balance underestimates the period by at most $2.0\%$ and overestimates the amplitude of $x_1$ by at most $1.1\%$; for example, for $a=3.5$ we have $T=2.551$, $A=0.536$ against the numerical values $T=2.598$, $A=0.530$. The figure-eight shape of the cycle in the $(x_1,x_3)$ plane is reproduced as well, whereas the amplitude of $x_3$ is underestimated ($Z=0.151$ against the half-range $0.195$), because the waveform of $x_3$ contains higher harmonics (Fig.~\ref{fghb}(d)).

The harmonic balance solution provides the initial point for the localization. For $a=3.6$ the point $\mathbf{x}_0=(A,0,0,A,0,0)$ with $A=0.5313$ lies at a distance of about $0.055$ from the numerically computed cycle, and the trajectory starting from it converges to the cycle. Then $a$ was decreased in steps $\Delta a=0.01$; at each step the system was integrated for 300 time units, and the final state was used as the initial state for the next step. No escape occurred along the path, and at $a=2$ the trajectory arrived at the hyperchaotic attractor: the Lyapunov exponents computed from the final state (transient $10^3$, averaging time $5\times10^4$) are $(0.1166,\,0.0234,\,0.0000,\,-0.1955,\,-0.9293,\,-0.9667)$, $D_{KY}=3.716$, in agreement with (\ref{eq8}) within the accuracy of the finite-time averages, and the standard deviations of the six variables, $(0.519,\,0.894,\,0.415,\,0.517,\,0.080,\,0.070)$, coincide with those obtained from $\mathbf{B}_0$, $(0.518,\,0.894,\,0.414,\,0.518,\,0.081,\,0.069)$. Thus the hidden hyperchaotic attractor is localized without any random search of initial conditions, starting from an analytically determined point; the continuation path follows the torus-breakdown route of Section~\ref{sec:bif}.

\subsection{Perpetual points and coexisting hidden attractors}\label{sec:pp}

Perpetual points \cite{Prasad2015,DudPLA2015} are the points at which the acceleration of the flow vanishes while the velocity does not, $\ddot{\mathbf{x}}=J(\mathbf{x})\mathbf{F}(\mathbf{x})=0$, $\mathbf{F}(\mathbf{x})\neq0$, where $J$ is the Jacobian matrix of the vector field $\mathbf{F}$ of (\ref{eq4}). Writing the six components of $J\mathbf{F}$ explicitly, one finds two families of perpetual points.

(i) The plane $\Pi=\{x_2=x_5=x_6=0,\ x_1+ax_4=0\}$, on which $\mathbf{F}=(0,0,-\exp(-x_1^2),0,0,0)$. This plane is invariant: the solutions starting on it are the straight lines $x_3(t)=x_3(0)-t\exp(-x_1^2)$ with the other variables constant, and they are unbounded. Hence $\Pi$ belongs to no basin of attraction.

(ii) For $x_2\neq0$, the numerical solution of $J\mathbf{F}=0$ from 4000 random initial guesses gives only the two points
\begin{equation}\label{eq18}
P_\pm=\Big(0,\,\pm\sqrt{1-(1+a)/k},\,0,\,0,\,0,\,0\Big),
\end{equation}
which exist for $k>1+a$. At $P_\pm$ we have $\mathbf{F}=(x_2,0,x_2^2-1,x_2,0,0)$, and the second component of $J\mathbf{F}$ equals $-x_2\left[1+a+k(x_2^2-1)\right]=0$, while the other components vanish identically.

\begin{figure}[H]
\centering
\includegraphics[width=\textwidth]{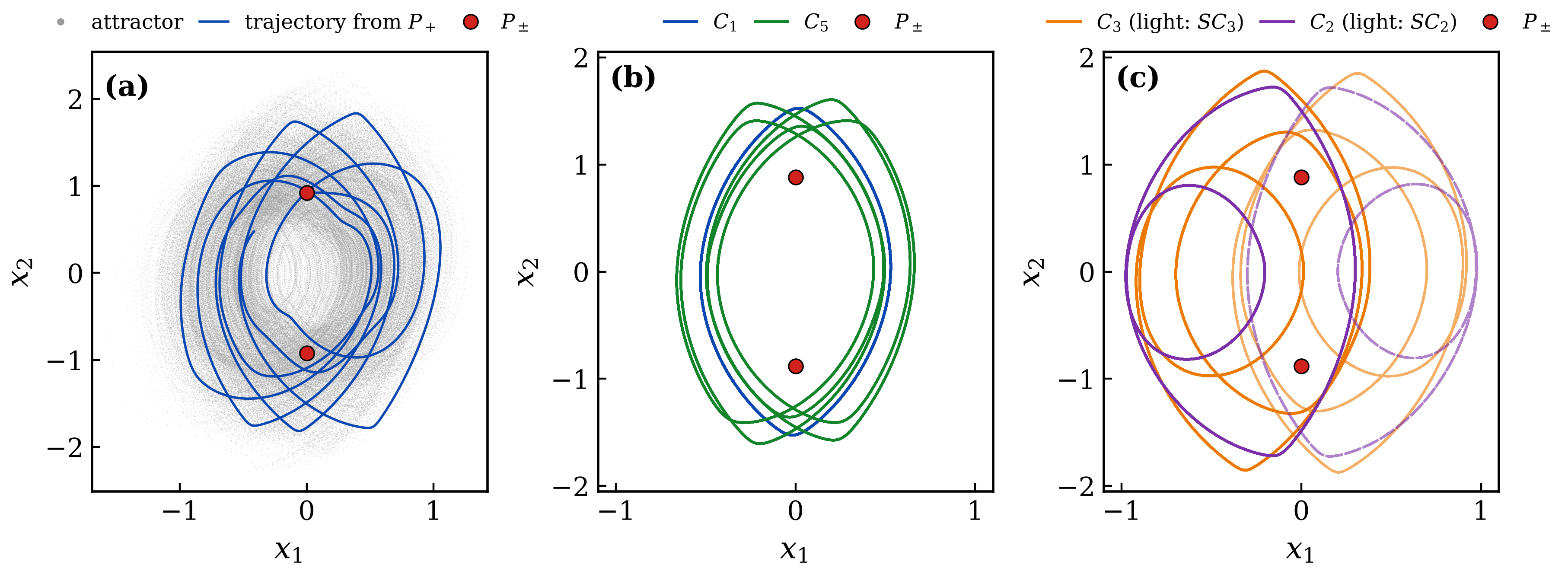}
\caption{Localization of hidden attractors of system (\ref{eq4}) from the perpetual points $P_\pm$ (\ref{eq18}) (red dots): (a) $a=2$, hyperchaotic attractor (grey) and the trajectory starting from $P_+$ during $0\le t\le25$ (blue); (b), (c) coexisting hidden periodic attractors for $a=3.5$ found from neighbourhoods of $P_\pm$: (b) symmetric cycles $C_1$ and $C_5$, (c) asymmetric cycles $C_3$, $C_2$ and their symmetric twins $SC_3$, $SC_2$ (light colours).}\label{fgpp}
\end{figure}

For $a=2$ the trajectories starting from $P_\pm$, as well as from 400 random initial points in the cubes $\|\mathbf{x}-P_\pm\|_\infty\le0.05$, all converge to the hyperchaotic attractor; none of them escapes during $3\times10^4$ time units (Fig.~\ref{fgpp}(a); the same holds for $a=2.5$). Thus, although the attractor is hidden with respect to equilibria, it is ``self-excited'' with respect to the perpetual points $P_\pm$ in the generalized sense discussed above, and $P_\pm$ provide a simple way to localize it.

More importantly, the neighbourhoods of $P_\pm$ reveal multistability that is invisible in the bifurcation diagrams of Section~\ref{sec:bif}. For $a=3.5$, where the continuation gives the single symmetric cycle $C_1$, the trajectories started from 800 random points in the same cubes converge to $C_1$ (89.9\%), to a symmetric cycle $C_5$ crossing the section $x_2=0$, $\dot x_2>0$ at five points (9.9\%), and to an asymmetric cycle $C_3$ with three points in the section (0.2\%) or its symmetric twin $SC_3$ (here $S$ is the symmetry (\ref{eq5})). In another sample one more asymmetric pair, $C_2$ and $SC_2$, with two points in the section was found (Fig.~\ref{fgpp}(b), (c)). The asymmetric cycles are shifted along $x_1$: the mean value of $x_1$ equals $-0.30$ on $C_3$ and $-0.48$ on $C_2$. Following these cycles by continuation in $a$ (step $0.02$), we found that $C_2$ (with $SC_2$) persists in the wide interval $2.92\lesssim a\lesssim5.7$, $C_3$ in $3.26\lesssim a\lesssim3.84$, and $C_5$ only in a narrow interval around $a=3.5$ ($3.44\lesssim a\lesssim3.52$). In particular, for $a=3$ the cycle $C_2$ coexists with the torus. All these attractors are hidden; they cannot be detected by continuation from a single initial point and have small basins, which illustrates why the search for hidden attractors requires a systematic exploration of the phase space \cite{Dud2016,Kuz2018,W25}. For $a=2$, on the contrary, no coexisting bounded attractor was found: the hyperchaotic attractor coexists only with unbounded solutions (Section~\ref{sec:basin}).

\subsection{Lyapunov dimension of the hyperchaotic attractor}\label{sec:ld}

The Kaplan--Yorke dimension (\ref{eq9}) was computed from the Lyapunov exponents averaged along one trajectory. This approach relies on the assumption of ergodicity, and the resulting value characterizes a typical trajectory rather than the attractor as a whole. A rigorous definition of the Lyapunov dimension and its connection with the Hausdorff dimension are discussed in detail by Kuznetsov \cite{KPLA2016,Kuz2018}. Let $\varphi^t(u)$ be the solution of (\ref{eq4}) with $\varphi^0(u)=u$, and let $\sigma_1(t,u)\ge\dots\ge\sigma_6(t,u)>0$ be the singular values of the fundamental matrix $D\varphi^t(u)$ of the variational equation. The finite-time Lyapunov exponents are $LE_i(t,u)=t^{-1}\ln\sigma_i(t,u)$, and the finite-time local Lyapunov dimension $d_L(\varphi^t,u)$ is given by the Kaplan--Yorke formula applied to these exponents,
\begin{equation}\label{eq19}
d_L(\varphi^t,u)=j(t,u)+\frac{LE_1(t,u)+\dots+LE_{j}(t,u)}{|LE_{j+1}(t,u)|},
\end{equation}
where $j(t,u)$ is the largest integer for which $LE_1(t,u)+\dots+LE_j(t,u)\ge0$. The finite-time Lyapunov dimension of an invariant compact set $K$ is $d_L(\varphi^t,K)=\sup_{u\in K}d_L(\varphi^t,u)$, and the Lyapunov dimension is $\dim_L K=\inf_{t>0}d_L(\varphi^t,K)=\lim_{t\to+\infty}d_L(\varphi^t,K)$. By the Douady--Oesterl\'e theorem, $\dim_H K\le d_L(\varphi^t,K)$ for any $t>0$ \cite{KPLA2016}; hence every finite-time value of the supremum is an upper estimate of the Hausdorff dimension of the attractor, and the Lyapunov dimension is the best estimate of this kind.

In numerical experiments the attractor $K$ is replaced by a finite set of its points and the time $t$ is finite \cite{Kuz2018}. We took $N=4000$ points of the hyperchaotic attractor for $a=2$ (one point every 10 time units after a transient of $10^3$) and computed $d_L(\varphi^t,u)$ at each point in two ways. For $t=5$, 10 and 25 the fundamental matrix was computed by integrating the variational equation without re-orthonormalization, and its singular values were found by the singular value decomposition (SVD). For larger $t$ this approach fails in double precision arithmetic, because the ratio $\sigma_1/\sigma_6$ grows as $e^{(LE_1-LE_6)t}\approx e^{1.09\,t}$ and the smallest singular values are lost; therefore, for $25\le t\le500$ the finite-time exponents were computed by the Benettin algorithm with re-orthonormalization (QR decomposition), whose finite-time values converge to the same limits for $t\to\infty$ \cite{Kuz2018}.

\begin{figure}[H]
\centering
\includegraphics[width=\textwidth]{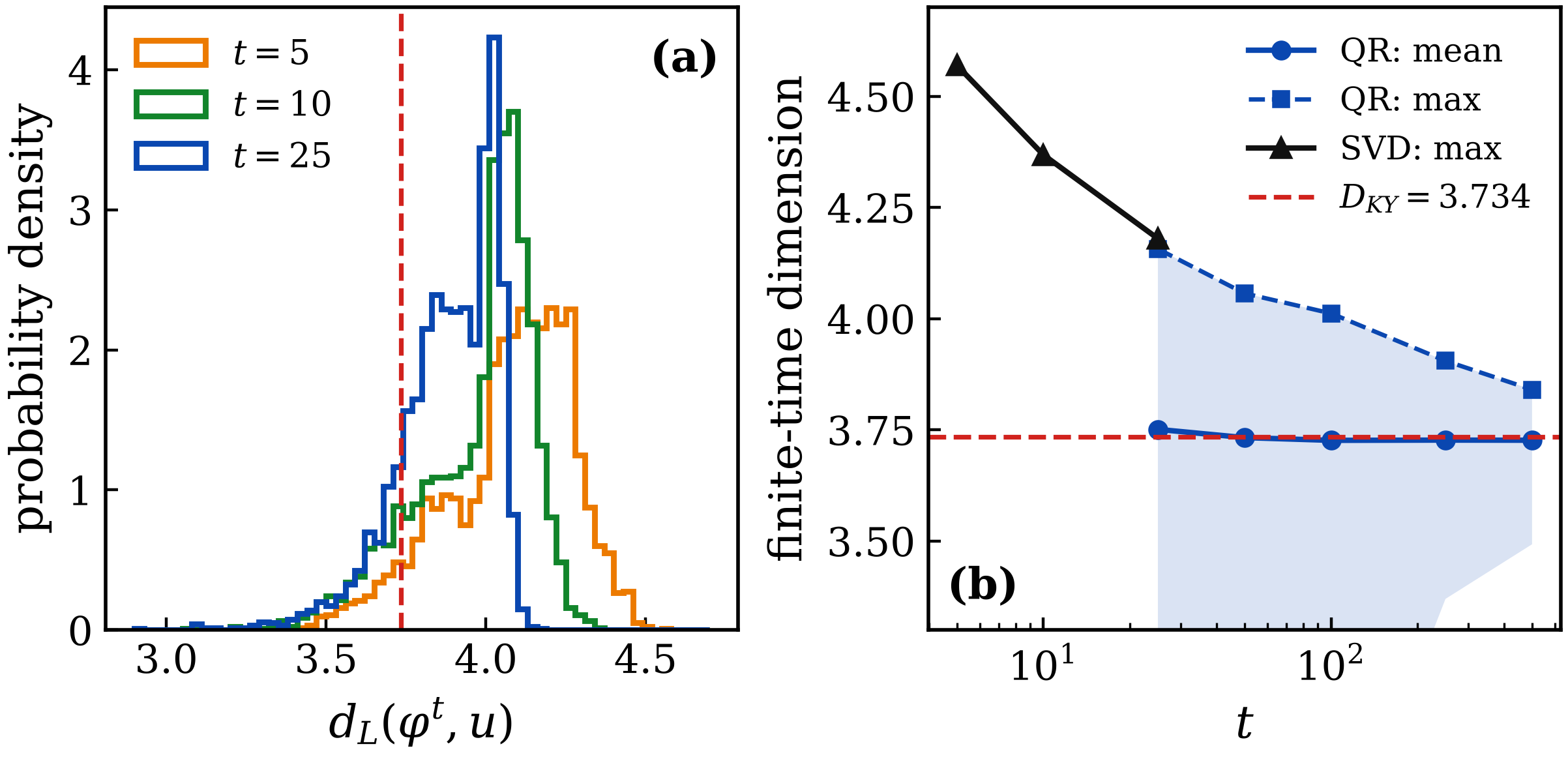}
\caption{Finite-time Lyapunov dimension of the hyperchaotic attractor for $a=2$ ($N=4000$ points on the attractor): (a) distributions of the local dimension $d_L(\varphi^t,u)$ computed by SVD for $t=5$, 10 and 25; (b) maximum over the points (SVD and QR) and mean (QR) versus $t$; the shaded region shows the range of the QR values, and the dashed line shows $D_{KY}=3.734$.}\label{fgld}
\end{figure}

The results are shown in Fig.~\ref{fgld}. The distributions of the local dimension over the attractor are wide (Fig.~\ref{fgld}(a)), and their means $4.08$, $3.97$ and $3.88$ for $t=5$, 10 and 25 decrease towards the Kaplan--Yorke value. The SVD estimates of the supremum are $d_L(\varphi^t,K)\approx4.57$, $4.37$ and $4.18$ for $t=5$, 10 and 25. The QR-based values give the mean $3.751$ for $t=25$ and $3.727$ for $t=500$, in agreement with $D_{KY}=3.734$, while their maximum over the $N$ points decreases from $4.16$ ($t=25$) to $4.06$, $4.01$, $3.91$ and $3.84$ for $t=50$, 100, 250 and 500; for $t=500$ the local values lie between $3.49$ and $3.84$ (standard deviation $0.046$). Hence, within the accuracy of the sampling of $K$, the Hausdorff dimension of the hyperchaotic attractor satisfies $\dim_H K\le d_L(\varphi^{500},K)\approx3.84$, and its Lyapunov dimension lies between the typical value $3.73$ and $3.84$. The wide spread of the local values for short times reflects the strong non-uniformity of the expansion rates on the attractor, which is typical for non-hyperbolic attractors.

For many self-excited attractors (Lorenz, H\'enon and others) the supremum of the local Lyapunov dimension is attained at an equilibrium embedded in the attractor (Eden's conjecture), and the Leonov method based on the direct Lyapunov method gives analytical upper bounds that coincide with the local dimension at this equilibrium, i.e. exact Lyapunov dimension formulas \cite{KPLA2016}. For the hidden attractor of system (\ref{eq4}) there are no equilibria, and the supremum can be attained only on trajectories lying in the attractor. We also tried the simplest form of the Leonov estimate: $\dim_H K\le j+s$ if $\sup_{\mathbf{x}}\left[\lambda_1(\mathbf{x})+\dots+\lambda_j(\mathbf{x})+s\lambda_{j+1}(\mathbf{x})\right]<0$, where $\lambda_1\ge\dots\ge\lambda_6$ are the eigenvalues of the symmetric part of the matrix $SJ(\mathbf{x})S^{-1}$ with a constant nonsingular matrix $S$. With $S=I$ and the supremum taken over $2\times10^5$ points of the attractor, the partial sums $\lambda_1+\dots+\lambda_j$ have the suprema $20.7$, $21.0$, $21.0$, $20.0$, $18.7$ and $-1.0$ for $j=1,\dots,6$, which gives only $\dim_H K\le5.91$; an optimized diagonal matrix $S$ improves this to $5.77$. The reason is the steep nonlinearity $\tanh(kx_3)$: the derivative $\partial\dot x_2/\partial x_3=-kx_2\cosh^{-2}(kx_3)$ reaches $k|x_2|\approx46$ when the trajectory crosses the switching layer $|x_3|\lesssim1/k$. These large instantaneous stretching rates are compensated by rotation during an oscillation period and therefore do not appear in the finite-time exponents, but they dominate any pointwise estimate. A non-trivial analytical bound would require a state-dependent transformation or a Lyapunov-like function in the Leonov method, which is an open problem; for this system the finite-time numerical approach is the practical tool.

\subsection{Hidden transient chaotic sets}\label{sec:transient}

Since system (\ref{eq4}) has no equilibria, its chaotic transient sets (chaotic saddles) are also hidden: they cannot be reached from neighbourhoods of equilibria, and their localization requires long integrations from suitable initial points \cite{Chen2017,Kuz2018}. Three such sets were found in Section~\ref{sec:bif} and Section~\ref{sec:basin}: the chaotic saddle that replaces the chaotic attractor near $a_{SN}$, the long chaotic transients for larger values of $a$, and the weakly leaky hyperchaotic set for $a<2$. Over a finite time interval, the finite-time Lyapunov exponents of a long-living transient set cannot be distinguished from those of an attractor \cite{Kuz2018}. For example, for $a=2.83$ the trajectory started from a point of the chaotic attractor for $a=2.76$ wanders chaotically for about $2.5\times10^3$ time units before it settles on the cycle $C_6$; the finite-time exponents over the interval $[0,10^3]$ are $(0.109,\,0.000,\,-0.004,\,-0.144,\,-0.952,\,-0.974)$, and the corresponding Kaplan--Yorke value $3.73$ coincides with the dimension of the chaotic attractor at $a<a_{SN}$. For $a=7$ (Fig.~\ref{fg7}) the finite-time exponents computed over successive windows of length 500 along the transient give $LE_1=0.11$--$0.23$ and local Kaplan--Yorke values $3.71$--$3.92$ for $t<4800$, whereas after the transient $LE_1\approx0.001$, as expected for the limit cycle. This explains the isolated spike of $LE_1$ near $a=2.877$ in Fig.~\ref{fg2}(b) and the need for long transients (5000 time units) in Table~\ref{tab1}: only after the transient has been discarded do the exponents characterize the attractor rather than a transient set.

\section{Electronic circuit design}\label{sec:circuit}

\begin{figure}[H]
\centering
\includegraphics[width=\textwidth]{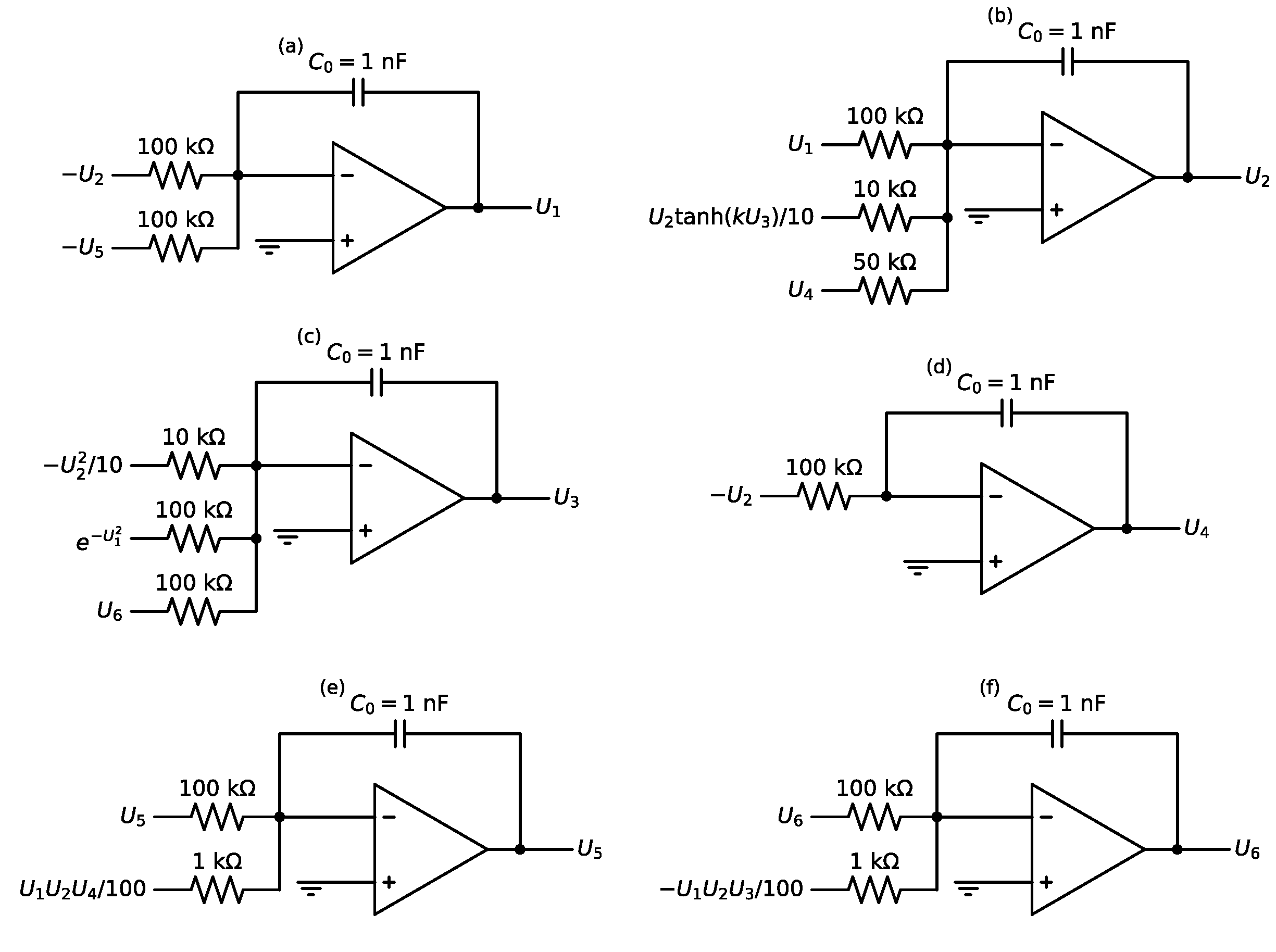}
\caption{Integrator modules realizing the equations (\ref{eq14}) for (a) $U_1$, (b) $U_2$, (c) $U_3$, (d) $U_4$, (e) $U_5$, (f) $U_6$ ($a=2$).}\label{fg12}
\end{figure}

The practical feasibility of the hyperchaotic system (\ref{eq4}) is demonstrated by its realization as an analog electronic circuit. Since the amplitudes of all state variables are of order unity, the state variables are represented directly by node voltages, $U_i=U_0x_i$ with $U_0=1$~V, and no amplitude rescaling is required. Applying Kirchhoff's laws to the inverting integrators of Fig.~\ref{fg12}, we obtain the circuit equations
\begin{equation}\label{eq14}
\left\{
\begin{aligned}
C_0\frac{dU_1}{d\tau} &= \frac{U_2}{R_{11}}+\frac{U_5}{R_{12}}\\
C_0\frac{dU_2}{d\tau} &= -\frac{U_1}{R_{21}}-\frac{U_2\,T(U_3)}{K R_{22}}-\frac{U_4}{R_{23}}\\
C_0\frac{dU_3}{d\tau} &= \frac{U_2^2}{K R_{31}}-\frac{G(U_1)}{R_{32}}-\frac{U_6}{R_{33}}\\
C_0\frac{dU_4}{d\tau} &= \frac{U_2}{R_{41}}\\
C_0\frac{dU_5}{d\tau} &= -\frac{U_5}{R_{51}}-\frac{U_1U_2U_4}{K^2 R_{52}}\\
C_0\frac{dU_6}{d\tau} &= -\frac{U_6}{R_{61}}+\frac{U_1U_2U_3}{K^2 R_{62}}
\end{aligned}
\right.
\end{equation}
where $\tau$ is the physical time, $K=10$~V is the scale factor of the AD633 analog multipliers ($W=XY/K$), $T(U_3)=U_0\tanh(kU_3/U_0)$ is the output of the hyperbolic tangent block and $G(U_1)=U_0\exp(-U_1^2/U_0^2)$ is the output of the Gaussian block. With $R_0=100$~k$\Omega$, $C_0=1$~nF and the time scale $t_0=R_0C_0=0.1$~ms ($\tau=t_0t$), the comparison of (\ref{eq14}) with (\ref{eq4}) gives
$$R_{11}=R_{12}=R_{21}=R_{32}=R_{33}=R_{41}=R_{51}=R_{61}=R_0=100~\mathrm{k}\Omega,$$
$$R_{22}=R_{31}=R_0/K=10~\mathrm{k}\Omega,\quad R_{23}=R_0/a=50~\mathrm{k}\Omega,\quad R_{52}=R_{62}=R_0/K^2=1~\mathrm{k}\Omega.$$
The signs in (\ref{eq14}) are obtained by feeding the integrators with inverted signals $-U_2$, $-U_3$, $-U_5$ (produced by three unity-gain inverters) or by interchanging the differential inputs of the multipliers. The products are formed by six AD633 multipliers: $U_2T$, $-U_2^2$, $U_1U_2$, $(U_1U_2)U_4$, $-(U_1U_2)U_3$ and $U_1^2$ (for the Gaussian block). With $t_0=0.1$~ms, the dominant oscillation period $T\approx3.61$ of the system corresponds to $0.36$~ms, i.e. to a frequency of about 2.8~kHz.

\begin{figure}[H]
\centering
\includegraphics[width=\textwidth]{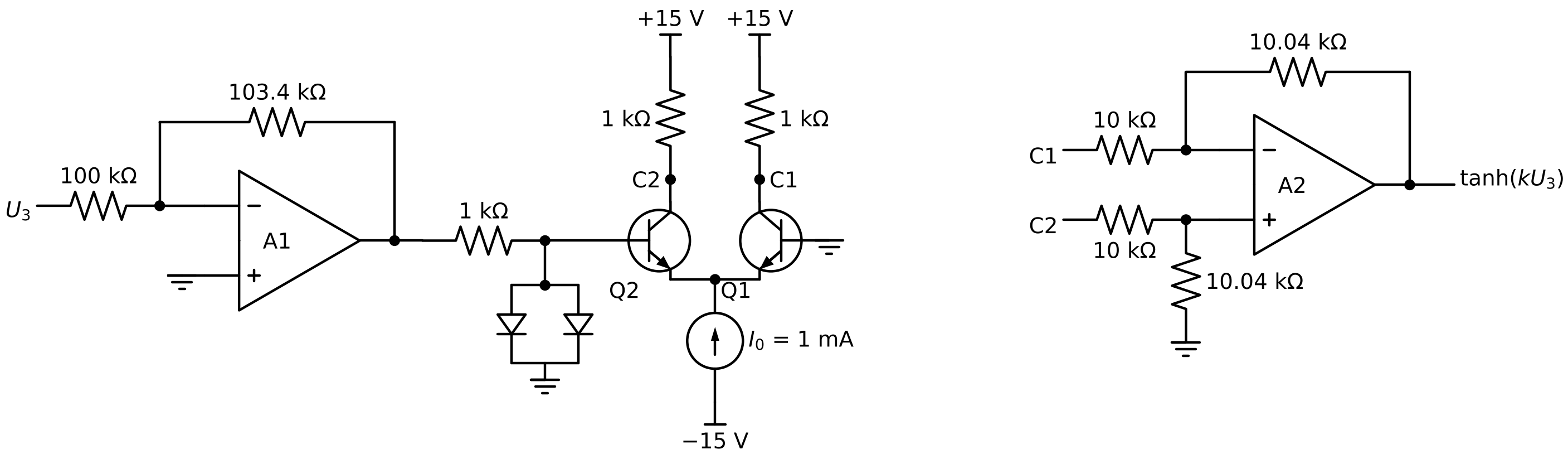}
\caption{Circuit realizing the hyperbolic tangent function $\tanh(kU_3)$, $k\approx20$: input amplifier A1 with protective clamp, differential pair Q1--Q2 and difference amplifier A2 (the nodes C1 and C2 are connected).}\label{fg13}
\end{figure}

\emph{Hyperbolic tangent block.} The function $\tanh(kU_3)$ is realized by an emitter-coupled pair of matched NPN transistors (Fig.~\ref{fg13}), a circuit widely used in the analog implementation of Hopfield neural networks \cite{8s}. The difference of the collector currents of the pair biased by the current $I_0$ is $\Delta I=\alpha I_0\tanh(V_d/2V_T)$, where $V_d$ is the differential input voltage and $V_T=k_BT/q\approx25.85$~mV is the thermal voltage at $T=300$~K. The required steepness $k=20$~V$^{-1}$ is therefore obtained with $V_d=2kV_TU_3\approx1.034\,U_3$, which is produced by the inverting amplifier A1 with gain $-103.4/100$. Two antiparallel diodes limit the base voltage to about $\pm0.6$~V; this protects the base--emitter junctions against reverse breakdown during the large excursions of $U_3$ and does not affect the output, because $\tanh(V_d/2V_T)$ is already saturated for $|V_d|>0.3$~V. With $I_0=1$~mA and collector resistors $R_C=1$~k$\Omega$, the difference amplifier A2 (gain $1.004\approx1/\alpha$) produces the output $T=\tanh(kU_3)$ in volts.

\begin{figure}[H]
\centering
\includegraphics[width=\textwidth]{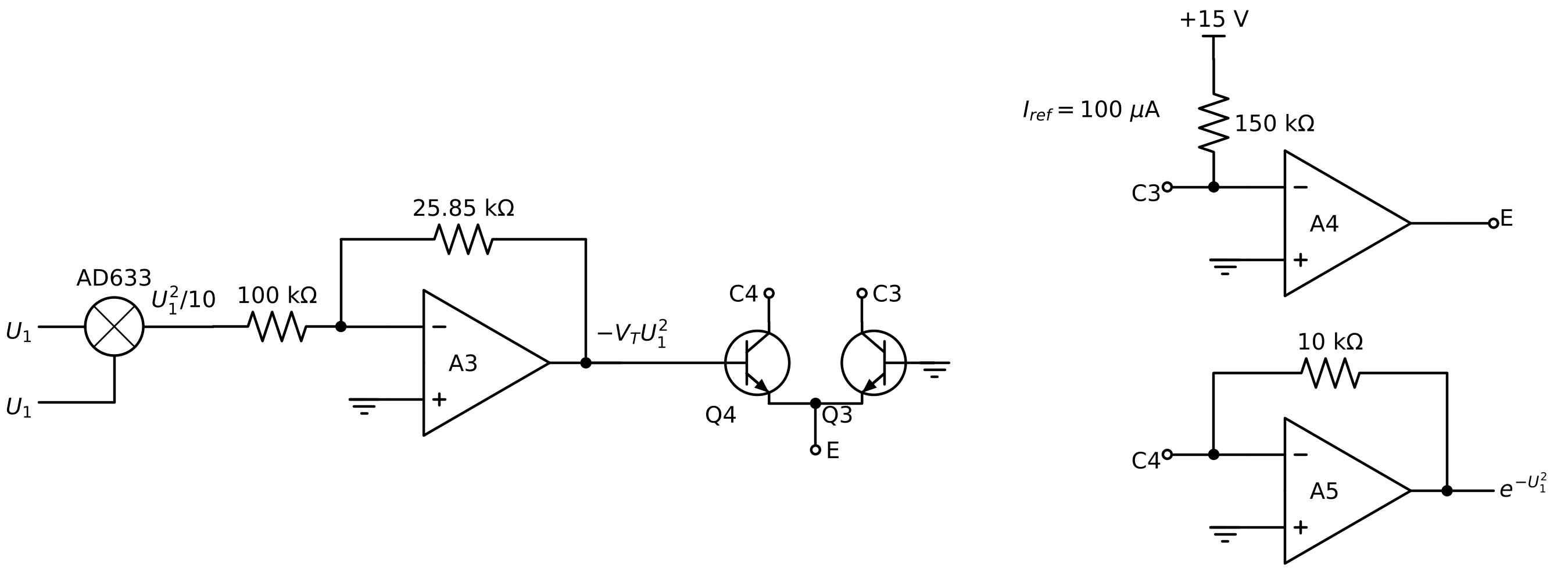}
\caption{Circuit realizing the Gaussian function $\exp(-U_1^2)$: AD633 squarer, attenuator A3, matched-pair exponential converter Q3--Q4 with reference loop A4 and transimpedance amplifier A5 (nodes with equal labels are connected).}\label{fg14}
\end{figure}

\emph{Gaussian block.} The function $\exp(-U_1^2)$ is realized by an exponential converter with a matched transistor pair (Fig.~\ref{fg14}). The AD633 multiplier forms $U_1^2/10$, and the inverting amplifier A3 with gain $-0.2585$ produces the base voltage $V_x=-V_TU_1^2$ of transistor Q4. The reference transistor Q3 carries the current $I_{ref}=15~\mathrm{V}/150~\mathrm{k}\Omega=100~\mu$A, which is enforced by the operational amplifier A4 driving the common emitter node. Since the two transistors share the emitter voltage, $I_{C4}=I_{ref}\exp(V_x/V_T)=I_{ref}\exp(-U_1^2)$, independently of the saturation current. The transimpedance amplifier A5 with a 10~k$\Omega$ feedback resistor converts this current into the output voltage $G=\exp(-U_1^2)$. Both nonlinear blocks depend on temperature through $V_T$; in a practical realization the transistor pairs should be thermally coupled (e.g. monolithic matched pairs), and the gains of A1 and A3 can be trimmed at the operating temperature.

\begin{figure}[H]
\centering
\includegraphics[width=\textwidth]{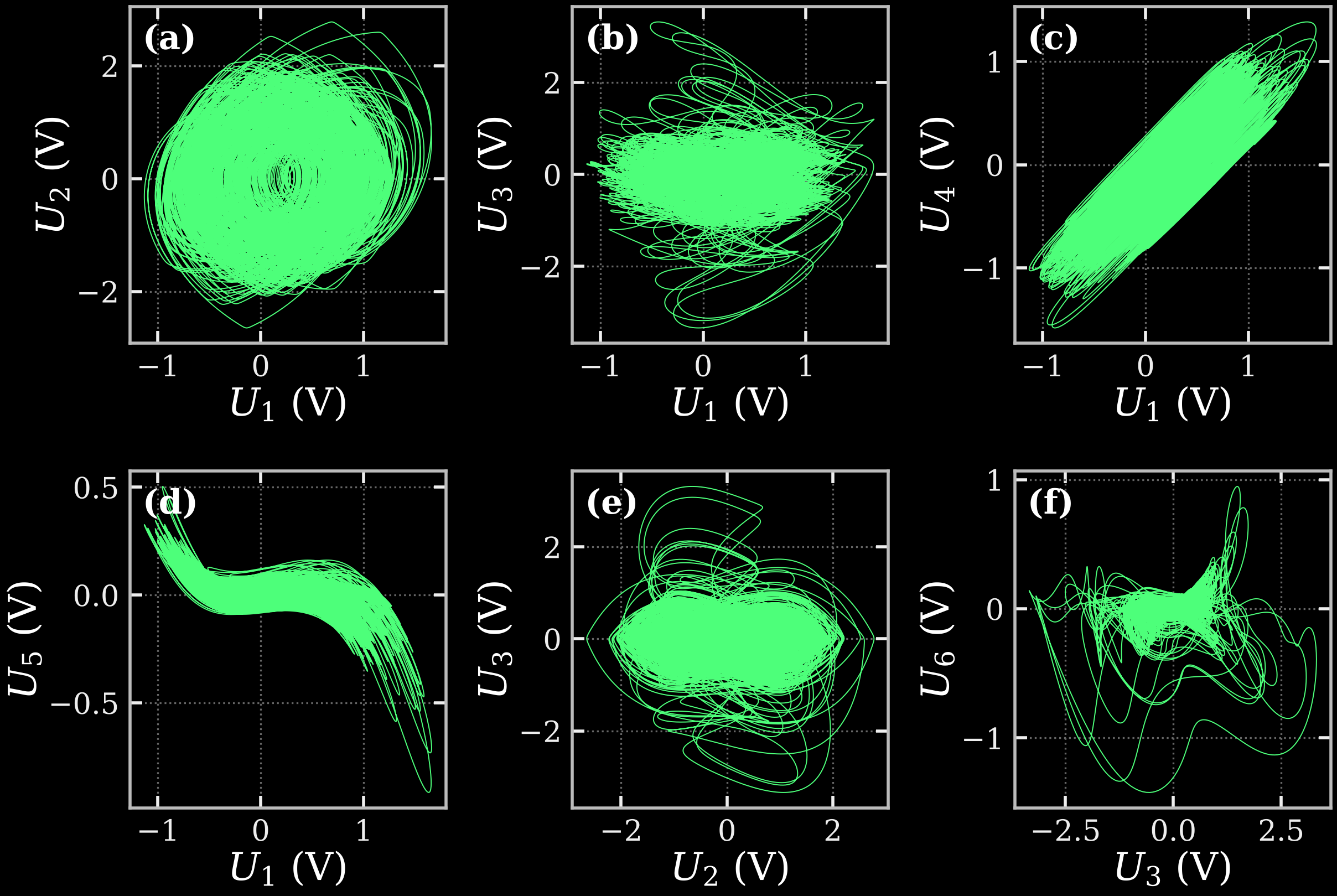}
\caption{Phase portraits of the circuit obtained by SPICE simulation ($a=2$, $R_{23}=50$~k$\Omega$): (a) $U_1$--$U_2$, (b) $U_1$--$U_3$, (c) $U_1$--$U_4$, (d) $U_1$--$U_5$, (e) $U_2$--$U_3$, (f) $U_3$--$U_6$.}\label{fg15}
\end{figure}

The complete circuit contains 14 operational amplifiers (four TL084 packages), six AD633 multipliers, four 2N2222 transistors, two 1N4148 diodes, six 1~nF capacitors and resistors, and is powered by $\pm15$~V. It was simulated in the circuit simulator ngspice \cite{ngspice}. The transistors were described by the standard Gummel--Poon model of the 2N2222, the operational amplifiers by a one-pole macromodel with open-loop gain $2\times10^5$, gain--bandwidth product 3~MHz and output limited to $\pm13.5$~V (TL084), and the multipliers by the behavioural transfer function of the AD633. The initial voltages of the integrator capacitors corresponded to $\mathbf{B}_0$. Figure~\ref{fg15} shows the phase portraits obtained from the simulated node voltages; they are in excellent agreement with the numerical results of Fig.~\ref{fg10}. For a quantitative comparison, the standard deviations of the node voltages $U_1,\dots,U_6$ over $10^4$ time units of the simulated circuit, $(0.53,\,0.89,\,0.46,\,0.51,\,0.075,\,0.080)$~V, agree with those of the numerical solution, $(0.52,\,0.89,\,0.41\text{--}0.44,\,0.52,\,0.080,\,0.067\text{--}0.079)$, within the statistical scatter of the latter over windows of the same length. The transistor blocks reproduce the ideal functions accurately: the Gaussian block with a maximum error of $3.4$~mV, and the hyperbolic tangent block with an rms deviation of $0.09$~V, which is concentrated in the steep zero-crossing region of $\tanh(kU_3)$ and is mainly due to the finite time resolution of the comparison.

\section{Conclusions}

In this paper, Sprott's 2020 time-reversible chaotic system with a hidden attractor was used as the basis for constructing a new six-dimensional hyperchaotic system. The main results are as follows.

\begin{enumerate}
\item Replacing the discontinuous function $\operatorname{sgn}z$ by $\tanh(kz)$ preserves the time reversibility, the absence of equilibria and the chaotic dynamics of Sprott's system; for $k\gtrsim30$ the Lyapunov spectrum approaches that of the original system, while the smooth form can be integrated with a constant step and realized with analog electronics.
\item The smooth system was extended to a 6D system with 13 terms and two cubic nonlinearities, $x_1x_2x_4$ and $x_1x_2x_3$, which feed back into the core oscillator. The construction (the new variable $x_4$ integrates $x_2$, and both cubic terms contain $x_2$) guarantees the absence of equilibria for all parameter values, so that all attractors are hidden. The system is uniformly dissipative, with divergence between $-3$ and $-1$, and symmetric under $(x_1,x_2,x_4,x_5)\to-(x_1,x_2,x_4,x_5)$.
\item With decreasing control parameter $a$ the system follows the torus-breakdown route to chaos: a limit cycle gives birth to a torus in a supercritical Neimark--Sacker bifurcation ($a\approx3.045$), the torus locks into resonant cycles $C_7$ and $C_6$, and the disappearance of $C_6$ in a saddle-node bifurcation ($a\approx2.803$) leads to a hard transition to chaos. The transitions are accompanied by hysteresis and by coexisting attractors (a torus and a resonant cycle; a chaotic set and a cycle). Hyperchaos with two positive Lyapunov exponents develops from chaos through a smooth growth of the second exponent and exists for $1.4\le a\lesssim2.5$. For $a=2$ the Lyapunov spectrum is $(0.1233,\,0.0231,\,0,\,-0.1993,\,-0.9312,\,-0.9662)$ and $D_{KY}=3.734$, compared with $D_{KY}=2.89$ for the underlying 3D system.
\item The hidden hyperchaotic attractor coexists with solutions escaping to infinity, and its basin of attraction has a complicated boundary; for $a<2$ the hyperchaotic set is weakly leaky, while for $a=2$ no escape was observed during $2.4\times10^7$ time units. Long chaotic transients occur for larger $a$. Offset boosting of $x_3$ (and $x_4$) shifts the attractor without changing its dynamics.
\item In the framework of the Leonov--Kuznetsov theory, all attractors and transient chaotic sets of the system are hidden, since it has neither real nor complex equilibria. The limit cycle is described by the harmonic balance method with errors below 2\% in the period and 1.1\% in the amplitude, and the continuation from the analytically found point localizes the hyperchaotic attractor without a random search. The perpetual points consist of an invariant plane filled with unbounded solutions and two isolated points $P_\pm$; their neighbourhoods belong to the basin of the hyperchaotic attractor for $a=2$ and reveal coexisting hidden periodic attractors for larger $a$ (for example, a pair of asymmetric cycles exists for $2.92\lesssim a\lesssim5.7$ together with the main branch). The finite-time Lyapunov dimension computed on 4000 points of the attractor gives $\dim_H K\le3.84$, while its mean value $3.727$ agrees with $D_{KY}$; the simplest Leonov-type analytical estimate is not informative ($\le5.77$) because of the steep nonlinearity $\tanh(kx_3)$.
\item A bit stream extracted from the hyperchaotic trajectory passes all fifteen NIST SP~800-22 tests, both for a single sequence and, in terms of pass proportions and uniformity of P-values, for a set of 200 sequences.
\item An analog circuit realization with transistor-based hyperbolic tangent and Gaussian function generators was designed, and its SPICE simulation reproduces the numerically obtained hyperchaotic attractor.
\end{enumerate}

Future work will address the experimental realization of the circuit, the synchronization of two such systems and their application to secure communication and image encryption.

\end{document}